\documentclass[11pt]{article}

\usepackage[T1]{fontenc}
\usepackage[utf8]{inputenc}
\usepackage[a4paper,hmargin=26mm,vmargin=25mm]{geometry}
\usepackage{amsmath,amssymb,amsthm,mathtools}
\usepackage{mathptmx}
\DeclareSymbolFont{cmcal}{OMS}{cmsy}{m}{n}
\DeclareSymbolFontAlphabet{\mathcal}{cmcal}
\usepackage{aliascnt}
\usepackage{authblk,microtype,enumitem,needspace}
\usepackage{xcolor}
\usepackage[most]{tcolorbox}
\usepackage{tikz}
\usetikzlibrary{positioning,arrows.meta,calc}
\usepackage{float}
\usepackage[font=small,labelfont=bf,labelsep=period]{caption}
\usepackage{titlesec}
\usepackage{placeins}

\allowdisplaybreaks[1]

\definecolor{cmpsectionrule}{HTML}{B9A6C4}
\titleformat{\section}[hang]
  {\normalfont\large\bfseries}{\thesection.}{0.72em}{}
  [\vspace{2pt}\color{cmpsectionrule}\titlerule]
\titleformat{\subsection}[hang]
  {\normalfont\normalsize\bfseries}{\thesubsection.}{0.68em}{}
\titlespacing*{\section}{0pt}{4.0ex plus 1.0ex minus .3ex}{1.9ex plus .3ex}
\titlespacing*{\subsection}{0pt}{3.0ex plus .6ex minus .2ex}{1.25ex plus .2ex}
\setlist[itemize]{topsep=4pt,itemsep=1.5pt,parsep=0pt}
\setlist[enumerate]{topsep=4pt,itemsep=1.5pt,parsep=0pt}

\definecolor{cmpthmframe}{HTML}{563A6E}    
\definecolor{cmpthmback}{HTML}{F0EAF5}     
\definecolor{cmppropframe}{HTML}{293F73}   
\definecolor{cmppropback}{HTML}{E9EEF8}    
\definecolor{cmplemmaframe}{HTML}{4C7185}  
\definecolor{cmplemmaback}{HTML}{EEF4F7}
\definecolor{cmpcorframe}{HTML}{347367}    
\definecolor{cmpcorback}{HTML}{ECF5F1}
\definecolor{cmpdefframe}{HTML}{3D7468}    
\definecolor{cmpdefback}{HTML}{EEF7F3}
\definecolor{cmpassframe}{HTML}{776386}    
\definecolor{cmpassback}{HTML}{F3F0F7}
\definecolor{cmpremarkframe}{HTML}{936D3D} 
\definecolor{cmpremarkback}{HTML}{FCF5E9}
\definecolor{cmpneutralframe}{HTML}{60758A}
\definecolor{cmpneutralback}{HTML}{EFF4F8}

\colorlet{paperpurple}{cmpthmframe}
\colorlet{paperpurpleframe}{cmpthmframe}
\colorlet{paperpurplefill}{cmpthmback}
\colorlet{papertheoremfill}{cmpthmback}
\colorlet{paperblue}{cmppropframe}
\colorlet{paperblueframe}{cmppropframe}
\colorlet{paperbluefill}{cmppropback}
\colorlet{paperbluealt}{cmplemmaframe}
\colorlet{paperbluealtframe}{cmplemmaframe}
\colorlet{paperbluealtfill}{cmplemmaback}
\colorlet{paperslate}{cmpcorframe}
\colorlet{paperslateframe}{cmpcorframe}
\colorlet{paperslatefill}{cmpcorback}
\colorlet{papergray}{cmpneutralframe}
\colorlet{papergrayframe}{cmpneutralframe}
\colorlet{papergrayfill}{cmpneutralback}
\colorlet{paperteal}{cmpcorframe}
\colorlet{papertealframe}{cmpcorframe}
\colorlet{papertealfill}{cmpcorback}
\colorlet{papersage}{cmpdefframe}
\colorlet{paperborder}{cmpneutralframe}
\colorlet{paperremarkframe}{cmpremarkframe}
\colorlet{paperremarkfill}{cmpremarkback}
\definecolor{paperlink}{HTML}{0000CC}
\definecolor{papercite}{HTML}{0000CC}
\definecolor{paperurl}{HTML}{0000CC}

\usepackage[hypertexnames=false,colorlinks=true,
  linkcolor=paperlink,citecolor=papercite,urlcolor=paperurl]{hyperref}
\DeclareUrlCommand\path{\urlstyle{rm}}
\usepackage[capitalise,noabbrev,nameinlink]{cleveref}
\crefname{boxtheorem}{Theorem}{Theorems}
\Crefname{boxtheorem}{Theorem}{Theorems}
\crefname{boxproposition}{Proposition}{Propositions}
\Crefname{boxproposition}{Proposition}{Propositions}
\crefname{boxcorollary}{Corollary}{Corollaries}
\Crefname{boxcorollary}{Corollary}{Corollaries}
\crefname{boxlemma}{Lemma}{Lemmas}
\Crefname{boxlemma}{Lemma}{Lemmas}
\crefname{boxdefinition}{Definition}{Definitions}
\Crefname{boxdefinition}{Definition}{Definitions}
\crefname{boxassumption}{Assumption}{Assumptions}
\Crefname{boxassumption}{Assumption}{Assumptions}
\crefname{boxremark}{Remark}{Remarks}
\Crefname{boxremark}{Remark}{Remarks}

\newtheoremstyle{cmpthmstyle}
  {12pt plus 2pt minus 1pt}{9pt plus 2pt minus 1pt}
  {\itshape}{}{\bfseries}{.}{.6em}{}
\newtheoremstyle{cmpdefstyle}
  {10pt plus 2pt minus 1pt}{8pt plus 2pt minus 1pt}
  {\normalfont}{}{\bfseries}{.}{.6em}{}

\theoremstyle{cmpthmstyle}
\newtheorem{boxtheorem}{Theorem}[section]
\newaliascnt{boxproposition}{boxtheorem}
\newtheorem{boxproposition}[boxproposition]{Proposition}
\aliascntresetthe{boxproposition}
\newaliascnt{boxcorollary}{boxtheorem}
\newtheorem{boxcorollary}[boxcorollary]{Corollary}
\aliascntresetthe{boxcorollary}
\newaliascnt{boxlemma}{boxtheorem}
\newtheorem{boxlemma}[boxlemma]{Lemma}
\aliascntresetthe{boxlemma}

\theoremstyle{cmpdefstyle}
\newaliascnt{boxdefinition}{boxtheorem}

\aliascntresetthe{boxdefinition}
\newaliascnt{boxassumption}{boxtheorem}

\aliascntresetthe{boxassumption}
\newaliascnt{boxremark}{boxtheorem}

\aliascntresetthe{boxremark}
\theoremstyle{plain}

\newif\ifcmpdraftboxes
\cmpdraftboxestrue
\tcbset{
  cmpbase/.style={
    enhanced jigsaw,breakable=false,
    arc=1.15mm,outer arc=1.15mm,
    boxsep=0pt,left=3.05mm,right=3.05mm,
    top=2.05mm,bottom=2.05mm,
    before skip=11pt plus 2pt minus 2pt,
    after skip=11pt plus 2pt minus 2pt,
    opacityback=1,opacityframe=1,
    coltext=black,
    parbox=false
  },
  cmpthm/.style={
    cmpbase,colframe=cmpthmframe,colback=cmpthmback,
    boxrule=1.0pt,leftrule=3.5pt
  },
  cmpprop/.style={
    cmpbase,colframe=cmppropframe,colback=cmppropback,
    boxrule=0.88pt,leftrule=3.1pt
  },
  cmplemma/.style={
    cmpbase,colframe=cmplemmaframe,colback=cmplemmaback,
    boxrule=0.77pt,leftrule=2.6pt
  },
  cmpcor/.style={
    cmpbase,colframe=cmpcorframe,colback=cmpcorback,
    boxrule=0.8pt,leftrule=2.7pt
  },
  cmpdefinition/.style={
    cmpbase,colframe=cmpdefframe,colback=cmpdefback,
    boxrule=0.8pt,leftrule=2.7pt
  },
  cmpassumption/.style={
    cmpbase,colframe=cmpassframe,colback=cmpassback,
    boxrule=0.75pt,leftrule=2.5pt
  },
  cmpremark/.style={
    cmpbase,colframe=cmpremarkframe,colback=cmpremarkback,
    boxrule=0.75pt,leftrule=2.4pt
  }
}
\ifcmpdraftboxes
  \tcolorboxenvironment{boxtheorem}{cmpthm}
  \tcolorboxenvironment{boxproposition}{cmpprop}
  \tcolorboxenvironment{boxlemma}{cmplemma}
  \tcolorboxenvironment{boxcorollary}{cmpcor}
  \tcolorboxenvironment{boxdefinition}{cmpdefinition}
  \tcolorboxenvironment{boxassumption}{cmpassumption}
  \tcolorboxenvironment{boxremark}{cmpremark}
\fi

\newcommand{\N}{\mathcal N}
\newcommand{\M}{\mathcal M}
\DeclareMathOperator{\Tr}{Tr}
\DeclareMathOperator{\id}{id}
\DeclareMathOperator{\supp}{supp}

\DeclareMathOperator{\diag}{diag}

\hypersetup{bookmarksdepth=2}

\hypersetup{pdftitle={Second-order classical capacity of several classes of quantum channels},
  pdfauthor={Zhiwei Song and Kun Fang}}
\DeclareMathOperator{\Var}{Var}
\newcommand{\arxiv}[1]{\href{https://arxiv.org/abs/#1}{arXiv:#1}}
\newcommand{\op}{\mathcal B}
\newcommand{\states}{\mathcal D}
\newcommand{\Mstar}{M^*}
\theoremstyle{cmpdefstyle}
\newaliascnt{boxexample}{boxtheorem}
\newtheorem{boxexample}[boxexample]{Example}
\aliascntresetthe{boxexample}
\crefname{boxexample}{Example}{Examples}
\Crefname{boxexample}{Example}{Examples}
\ifcmpdraftboxes
  \tcolorboxenvironment{boxexample}{cmpremark}
\fi
\theoremstyle{plain}

\title{\Large\textbf{Second-order classical capacity of\\
several classes of quantum channels}}
\author[1]{Zhiwei Song \thanks{zhiweisong@cuhk.edu.cn}}
\author[1]{Kun Fang \thanks{kunfang@cuhk.edu.cn}}
\affil[1]{\small{School of Data Science, The Chinese University of Hong Kong, Shenzhen,
Guangdong, 518172, China}}
\date{\today}

\begin{document}
\maketitle

\begin{abstract}
A central question in quantum information theory is whether entangled
encoding improves classical communication. Even when product codewords
attain the classical capacity of a quantum channel, entangled encoding
might still offer an advantage at finite blocklength. We give a
sufficient condition for product codewords to remain optimal at
second order. Specifically, we require that the channel preserve,
up to a vanishing average loss, the mutual information between its
input and the output of an auxiliary channel as the joint ensemble
approaches optimality. The convergence must be uniform over auxiliary
channels. This condition implies strong additivity of the Holevo information,
and we show that the converse fails. By verifying the condition, we
establish the second-order expansion of the classical capacity for
entanglement-breaking (EB) channels, their complements, channels
covariant under all diagonal unitaries, and all qubit-to-qubit
channels. We also construct an EB channel with strictly positive
dispersion for which product codes exceed the Gaussian approximation
by at least a positive multiple of $n^{1/3}$. This rules out a universal $O(\log n)$
remainder even in the positive-dispersion regime.
\end{abstract}
\setcounter{tocdepth}{1}
\tableofcontents
\clearpage

\section{Introduction}\label{sec:introduction}

Determining the limits of reliable classical communication over noisy
quantum channels is a central problem in quantum information theory.
The classical capacity $C(\N)$ of a finite-dimensional memoryless
quantum channel $\N$ is the highest asymptotic transmission rate
achievable with vanishing error. By the Holevo--Schumacher--Westmoreland
(HSW) theorem, it is characterized by the regularized Holevo
information~\cite{SW97,Hol98},
\begin{equation}
 C(\N)=\lim_{n\to\infty}\frac{1}{n}\chi(\N^{\otimes n}).
 \label{eq:regularized}
\end{equation}

Let $\Mstar(n,\varepsilon)$ be the largest number of equiprobable
messages transmissible in $n$ uses of $\N:A\to B$ with average or
maximal error at most $\varepsilon$. We allow entangled codewords
and collective decoding, with no feedback or preshared entanglement.
All logarithms are to base two. By the exponential strong
converse~\cite{ct,bt}, the leading term of $\log \Mstar(n,\varepsilon)$
is $nC(\N)$ for every fixed $\varepsilon\in(0,1)$.

For product codewords, the highest achievable rate is the one-use
Holevo information $\chi(\N)$, which can be strictly smaller than
$C(\N)$~\cite{has}. Even when $C(\N)=\chi(\N)$, entangled codewords
might still improve the term of order $\sqrt n$.

The second-order term for product codewords is known for arbitrary
quantum channels~\cite[Corollary~7]{tt}. For unrestricted encoding,
second-order expansions are known for image-additive channels~\cite[Corollary~6]{tt},
including classical--quantum channels~\cite{DL15}. More recently,
third-order expansions were obtained for depolarizing and unital
qubit channels with positive dispersion under average
error~\cite[Theorem~2 and Corollary~16]{swtf}. The problem of determining
the precise second-order coefficient for entanglement-breaking (EB)
and Hadamard channels was raised in~\cite[discussion following
Eq.~(37)]{tt}.

In this work, we give a sufficient condition for product codewords
to remain optimal at second order. To compare one use of $\N$ with
the remaining uses, we regard the latter as an auxiliary channel.
More generally, for any channel $\M:A'\to B'$ and joint input
ensemble $\{p_x,\rho^x_{AA'}\}$ with classical label $X$, let
\begin{equation}
 \xi^x_{AB'}=(\id_A\otimes\M)(\rho^x),\qquad
 \omega^x_{BB'}=(\N\otimes\id_{B'})(\xi^x).
 \label{eq:jointstates}
\end{equation}
Let $\xi$ and $\omega$ denote the corresponding states with register
$X$. By data processing, $I(A:B')_{\xi^x}\ge I(B:B')_{\omega^x}$
for each $x$. We require the average loss to vanish as the output
Holevo information $I(X:BB')_\omega$ approaches $\chi(\N\otimes\M)$.

\begin{boxtheorem}[Optimal ensembles and data processing]\label{thm:public}
Let $\N:A\to B$ be a finite-dimensional channel. Suppose that for
every sequence of auxiliary channels and joint input ensembles,
\begin{equation}
 \begin{gathered}
 \chi(\N\otimes\M)-I(X:BB')_\omega\longrightarrow 0\\[-2pt]
 \Downarrow\\[-2pt]
 I(A:B'\mid X)_\xi-I(B:B'\mid X)_\omega\longrightarrow 0 .
 \end{gathered}
 \tag{P}\label{eq:preserve}
\end{equation}
Then $\chi(\N\otimes\M)=\chi(\N)+\chi(\M)$ for every $\M$.
In particular, $C(\N)=\chi(\N)$.
For each fixed $\varepsilon\in(0,1)$, under average or maximal error,
\begin{equation}
 \log \Mstar(n,\varepsilon)=nC(\N)+
       \sqrt{nV_\varepsilon(\N)}\,\Phi^{-1}(\varepsilon)+o(\sqrt n).
 \label{eq:main}
\end{equation}
\end{boxtheorem}

Here $\Phi$ is the standard normal distribution function and
$V_\varepsilon(\N)$ is the $\varepsilon$-channel dispersion, given by
\begin{equation}
 V_\varepsilon(\N)=
 \begin{cases}
 V_-(\N),&0<\varepsilon\le 1/2,\\
 V_+(\N),&1/2<\varepsilon<1,
 \end{cases}
 \label{eq:epsilon-dispersion}
\end{equation}
where $V_-$ and $V_+$ are the minimum and maximum average relative
entropy variances over optimal one-use ensembles, respectively,
as defined in Eq.~\eqref{eq:disp}.

The coefficient of $\sqrt n$ in \eqref{eq:main} coincides with
that for product codewords. In Section~\ref{sec:strong} we derive
an equivalent form of \eqref{eq:preserve} involving a measurement
on a single input. This allows us to verify \eqref{eq:preserve}
for the following classes in Section~\ref{sec:apps}.

\Needspace{12\baselineskip}
\begin{boxcorollary}[Channel classes]\label{cor:classes}
The expansion \eqref{eq:main} holds for each of the following classes
under average or maximal error.
\begin{enumerate}
 \item Entanglement-breaking channels and their complements
 (Hadamard channels).
 \item Channels with equal input and output dimension that obey
 $\N(V\rho V^\dagger)=V\N(\rho)V^\dagger$ for every diagonal unitary
 $V$ in fixed input and output bases.
 \item All qubit-to-qubit channels and, more generally, channels
 of the form \eqref{eq:rows} satisfying \eqref{eq:rowtest}.
\end{enumerate}
\end{boxcorollary}

The first assertion of Theorem~\ref{thm:public} is known as
\emph{strong additivity} of the Holevo information. It was previously
established for
EB channels~\cite{shor}, their complements~\cite[Theorem~7]{kmnr},
channels covariant under all diagonal unitaries~\cite[Theorem~4.2]{wu},
and qubit-to-qubit channels~\cite{kit,wu}. Item~1 of
Corollary~\ref{cor:classes} answers the question raised in~\cite{tt}.
The first version of this work used the measure-and-prepare
representation of EB channels~\cite{HSR03} directly in the coding
converse. Here we use this representation only to verify
\eqref{eq:preserve} for EB channels and their complements.
For items~2 and~3, we
analyze near equality in a Schur-weighted block entropy
inequality~\cite{wu}. Section~\ref{sec:closure} treats tensor
products and direct sums.

Strong additivity alone does not imply \eqref{eq:preserve},
as shown in Proposition~\ref{prop:separation}. The additional
requirement concerns nearly optimal ensembles. For $n$ uses of $\N$,
the dimension of the auxiliary channel $\M=\N^{\otimes(n-1)}$ can
grow with $n$, so we require a bound uniform in $\M$.
Equivalently, \eqref{eq:preserve} requires that for every $\eta>0$
there be a $\delta>0$, depending only on $\N$ and $\eta$, such that
for every $\M$ and every joint ensemble,
\begin{equation}
 \chi(\N\otimes\M)-I(X:BB')_\omega\le\delta
 \quad\Longrightarrow\quad
 I(A:B'\mid X)_\xi-I(B:B'\mid X)_\omega\le\eta .
 \label{eq:uniform-preservation}
\end{equation}

The correlations themselves can be large. For example, let
$\N=\Tr_Q$ on $PQ$ and let $\M$ be the identity on $A'$ with
$|A'|=|P|=d$. The uniform ensemble on a maximally entangled basis
of $PA'$ with $Q$ fixed attains $\chi(\N\otimes\M)=2\log d$,
and both conditional mutual informations equal $2\log d$.
Example~\ref{ex:discard} verifies \eqref{eq:preserve} for $\N$.

The achievability part of Theorem~\ref{thm:public} follows from
the product-input bound~\cite[Eq.~(31)]{tt} under average error
and from expurgation under maximal error. For the converse, we relate the
global decoding problem to the statistics of conditional single-use
outputs. At optimality, equality in data processing gives strong
additivity through the structure of quantum Markov states. For
ensembles approaching optimality, we study the limiting input
marginals of signals with nonvanishing weight. On the support of
each such marginal,
one subsystem is transmitted perfectly to the receiver and the other
to the environment. The transmitted subsystem may remain entangled
with the other outputs, but its spectral fluctuations cancel in a
difference of second moments.

\begin{figure}[!htbp]
\centering
\begin{tikzpicture}[
 box/.style={draw=paperblue!75,fill=paperbluefill,rounded corners=2pt,
   align=center,font=\small,inner xsep=5pt,inner ysep=5pt,text width=6.85cm},
 wide/.style={box,text width=12.4cm},
 arrow/.style={-{Latex[length=1.7mm]},semithick,draw=paperblue}]
 \node[wide,draw=paperpurple,fill=paperpurplefill] (p)
 {\textbf{Data processing for nearly optimal ensembles \eqref{eq:preserve}}};
 \node[box] (add) at (-3.78,-1.38)
 {\textbf{Exact equality}\\Strong additivity of $\chi$\\Proposition~\ref{prop:exact}};
 \node[box] (local) at (3.78,-1.38)
 {\textbf{Near equality}\\Structure of the limiting input supports\\Proposition~\ref{prop:equivalence}};
 \draw[arrow] (p.south -| add.north)--(add.north);
 \draw[arrow] (p.south -| local.north)--(local.north);
 \node[wide,below=5mm of $(add.south)!0.5!(local.south)$] (step)
 {\textbf{One-step Gaussian comparison}\\
 Local variance and choice of measurement
 \quad (Section~\ref{sec:variance} and Proposition~\ref{prop:onestep})};
 \draw[arrow] (add.south)--(step.north -| add.south);
 \draw[arrow] (local.south)--(step.north -| local.south);
 \node[box,below=5mm of step.south,xshift=-3.78cm] (upper)
 {\textbf{Converse}\\Joint tests and a common reference\\Sections~\ref{sec:iteration}--\ref{sec:finish}};
 \node[box,below=5mm of step.south,xshift=3.78cm] (lower)
 {\textbf{Achievability}\\Product-input coding bound\\\cite[Eq.~(31)]{tt}};
 \draw[arrow] (step.south -| upper.north)--(upper.north);
 \node[wide,draw=paperslate,fill=paperslatefill,
       below=5mm of $(upper.south)!0.5!(lower.south)$] (result)
 {\textbf{Second-order classical capacity}\quad
 Theorem~\ref{thm:public}};
 \draw[arrow] (upper.south)--(result.north -| upper.south);
 \draw[arrow] (lower.south)--(result.north -| lower.south);
\end{tikzpicture}
\caption{Proof of the converse in Theorem~\ref{thm:public} and the
matching product-input bound.}
\label{fig:proof-framework}
\end{figure}
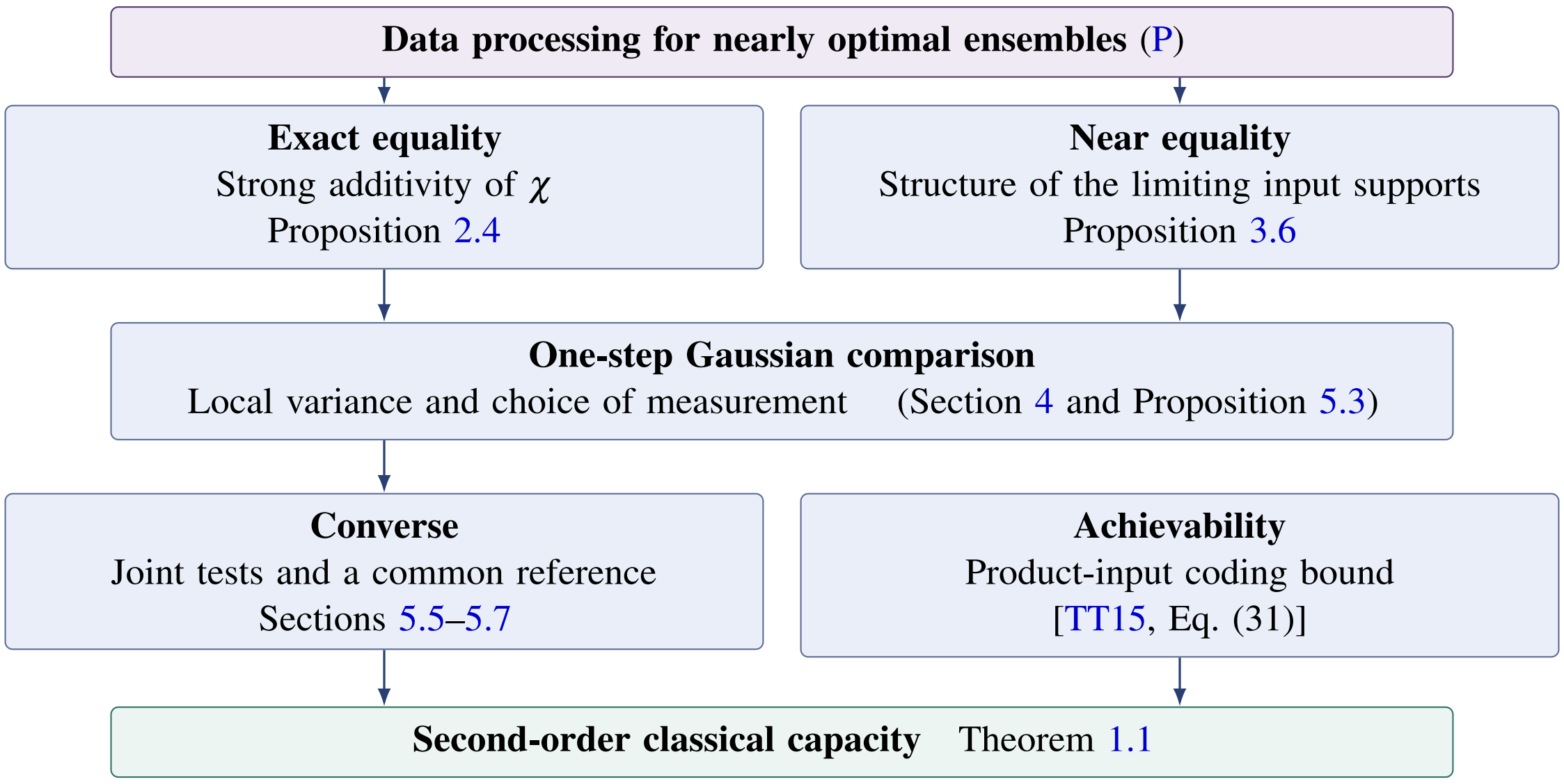

We visit the channel uses in a random order. At each step, we compare
a smoothed test on the full output with a test on the remaining
outputs after measuring one input. This allows us to replace the
contribution of that use by a Gaussian increment. A common reference
state for all messages lets us bound the limiting variance by the
two extrema in Eq.~\eqref{eq:disp}. The resulting converse matches
the product-code bound. Figure~\ref{fig:proof-framework} summarizes
the proof.

Finally, for classical--quantum channels with a finite input alphabet
and positive dispersion, the remainder in \eqref{eq:main} is $O(\log n)$
under average error~\cite[Theorem~4]{tt}. At zero dispersion, a
classical channel can have a positive correction of order $n^{1/3}$
for $\varepsilon>1/2$~\cite[Theorem~51]{Pol10}. In
Appendix~\ref{app:third-order}, we construct an EB channel with
commuting outputs and $V_-=V_+>0$ for which product codes achieve a
correction of at least this order for every fixed
$\varepsilon\in(0,1)\setminus\{1/2\}$. The channel is fixed, while
the four input states used in the codes vary with the blocklength.
\FloatBarrier

\section{Preliminaries}\label{sec:prelim}
\subsection{Notation and coding model}
All systems are finite dimensional. Write $\op(A)$ and $\states(A)$
for the operators and states on $A$, $|A|$ for its dimension,
$\|\cdot\|_p$ for the Schatten $p$-norm and $\mathcal L^*$ for the
Hilbert--Schmidt adjoint of a map. Logarithms act on supports, with
$0\log 0=0$. For $X,Y\ge0$ we use
\begin{equation}
 S(X)=-\Tr X\log X,\qquad
 D(X\Vert Y)=\Tr X(\log X-\log Y)+(\log e)\Tr(Y-X)
 \label{eq:relative}
\end{equation}
when $\supp X\subseteq\supp Y$, and set $D(X\Vert Y)=+\infty$
otherwise. In particular, $S$ also acts on unnormalized operators.
For states with finite relative entropy define
\begin{equation}
 V(\rho\Vert\sigma)
 =\|(\log\rho)\sqrt\rho-(\log\sigma)\sqrt\rho\|_2^2
    -D(\rho\Vert\sigma)^2 .
 \label{eq:var}
\end{equation}

An $(n,M)$ code consists of states $\rho_m\in\states(A^{\otimes n})$
and a positive operator-valued measure (POVM) $(T_m)_{m=1}^M$ on
$B^{\otimes n}$. The average and maximal error probabilities
are, respectively,
\begin{equation}
 1-\frac1M\sum_m\Tr T_m\N^{\otimes n}(\rho_m),\qquad
 1-\min_m\Tr T_m\N^{\otimes n}(\rho_m).
\end{equation}

\subsection{Capacity center and dispersion}
Let $\mathcal S=\N(\states(A))$. We restrict the output system to the
joint support of $\mathcal S$ when evaluating divergences and constructing
the reference states.
By the divergence radius theorem~\cite[Theorem~2]{tt},
\begin{equation}
 \chi(\N)=
 \max_{\{p_i,w_i\}_i}
 \left\{ S\left(\sum_i p_iw_i\right)-\sum_i p_iS(w_i)\right\}
 =\min_{\tau\in\states(B)}\max_{w\in\mathcal S}D(w\Vert\tau),
 \label{eq:radius}
\end{equation}
where the maximum is over finite probability ensembles of outputs.
The center $\sigma$ minimizing the last expression is unique and
faithful on this support. An output $w$ is \emph{peripheral} if
$D(w\Vert\sigma)=\chi(\N)$. An ensemble is optimal precisely when all
its positive-weight outputs are peripheral and its mean is $\sigma$,
since the average divergence equals the Holevo information plus
the divergence of the mean. Strict convexity of $D(\cdot\Vert\sigma)$
implies that refining an input with peripheral output leaves its
output unchanged.

Let $V_-$ and $V_+$ denote the minimum and maximum, respectively, of
\begin{equation}
 \sum_i p_i V(w_i\Vert\sigma),\qquad
 w_i\in\mathcal S,\quad D(w_i\Vert\sigma)=\chi(\N),\quad\sum_i p_iw_i=\sigma .
 \label{eq:disp}
\end{equation}
Both extrema are attained by compactness of the convex hull of
the pairs $(w,V(w\Vert\sigma))$ for peripheral $w$. Continuity
at singular outputs follows from $s(\log s)^2\to0$ as $s\downarrow0$.

\subsection{Data processing and recovery}\label{sec:recover}
We use $I(J:K)=S(J)+S(K)-S(JK)$ and
$I(J:K\mid L)=I(J:KL)-I(J:L)$.
For the joint states in \eqref{eq:jointstates}, the vanishing loss in
\eqref{eq:preserve} admits two equivalent descriptions.

\begin{boxproposition}[Equivalent formulations]\label{prop:readings}
In \eqref{eq:preserve} one can restrict to pure joint signals.
For either choice of signals, the conclusion of the implication
admits the following two equivalent formulations.
\begin{enumerate}
\item For a Stinespring isometry $U:A\to BE$ of $\N$ and
$\Omega=U\xi U^\dagger$,
\begin{equation}
 I(E:B'\mid BX)_\Omega\longrightarrow0 .
 \label{eq:markov}
\end{equation}
\item There exist recovery channels $\mathcal D_x:B\to A$, allowed
to depend on the ensemble and on $x$, such that
\begin{equation}
 \sum_xp_x\big\|\xi^x_{AB'}-
   (\mathcal D_x\otimes\id_{B'})(\omega^x_{BB'})\big\|_1
 \longrightarrow0 .
 \label{eq:recovery}
\end{equation}
\end{enumerate}
\end{boxproposition}
\begin{proof}
Put $R=B'$ and $L_x=I(E:R\mid B)_{\Omega^x}$. By the chain rule
the loss is $\sum_xp_x L_x$. The recovery theorem~\cite{fr} in its
universal form~\cite[Theorem~2.1 and Remark~2.3]{sfr} gives a map
$B\to BE$ depending only on $\Omega^x_{BE}$, recovering that
marginal exactly and attaining root fidelity at least $2^{-L_x/2}$
with $\Omega^x_{BER}$. Composing with a channel left inverse of $U$
gives $\mathcal D_x$. For the recovered state $\widehat\xi$,
\begin{equation}
 \|\xi-\widehat\xi\|_1
 \le 2\sum_xp_x\sqrt{1-2^{-L_x}}\le2\sqrt{\frac{1}{\log e}\sum_xp_xL_x}.
\end{equation}
Conversely, the loss is bounded above by
$I(A:R\mid X)_\xi-I(A:R\mid X)_{\widehat\xi}$ by data processing.
This tends to zero under \eqref{eq:recovery} by uniform continuity
of $I(A:RX)-I(A:X)$ for fixed $A$~\cite[Proposition~2]{shi19}.

Finally refine each mixed signal into pure signals with an extra
label $J$. Refinement increases the Holevo information by
$I(J:BR\mid X)$, which cannot exceed the original Holevo deficit.
By the chain rule and strong subadditivity,
\begin{equation}
 I(E:R\mid BX)\le I(EJ:R\mid BX)
 \le I(J:BR\mid X)+I(E:R\mid BXJ).
\end{equation}
This proves the claim for mixed signals from the pure case.
\end{proof}

\begin{boxexample}[Discarding a subsystem]\label{ex:discard}
The channel $\N=\Tr_Q$ on $A=PQ$ satisfies \eqref{eq:preserve}.
In fact, one can recover by simply adjoining the original marginal
on $Q$ for each signal.
\end{boxexample}
\begin{proof}
For any state on $QR$, an informationally complete POVM on $Q$
with outcome $J$ and dual operators $D_j$ gives
\begin{equation}\label{eq:reconstruction}
 \|\rho_{QR}-\rho_Q\otimes\rho_R\|_1
 \le K_Q\|\rho_{JR}-\rho_J\otimes\rho_R\|_1
 \le K_Q\sqrt{\frac{2I(J:R)}{\log e}},
\end{equation}
where $K_Q=\max_j\|D_j\|_1$. The two inequalities follow from
linear reconstruction and Pinsker's inequality, respectively. Apply this to
each signal with $R=PB'$. Measuring $Q$ before transmission gives a
valid refinement, so
$I(J:PB'\mid X)\le\chi(\N\otimes\M)-I(X:PB')$. Averaging
\eqref{eq:reconstruction} proves \eqref{eq:recovery} with
$\mathcal D_x(\nu)=\xi^x_Q\otimes\nu$.
\end{proof}

\subsection{Strong additivity from exact equality}
Write $E_{\rm F}(K:L)$ for the minimum average marginal entropy over
pure decompositions of the state on $KL$.
For a pure state on $PQRF$, measure $P$ by a rank-one informationally
complete POVM with outcome $i$. Then
\begin{equation}\label{eq:ic-loss}
 S(PR)-E_{\rm F}(R:F)\ge I(i:QF)\ge
 \frac{\log e}{2K_P^2}\|\rho_{PQF}-\rho_P\otimes\rho_{QF}\|_1^2.
\end{equation}
Indeed, by convexity and entropy concavity,
$E_{\rm F}(R:F)\le\sum_i p_i S(R)_i=\sum_i p_i S(QF)_i$,
where the equality uses conditional purity. Now $S(PR)=S(QF)$,
and the second bound follows from \eqref{eq:reconstruction}. Interchanging $P,Q$ and $R,F$ gives the same estimate
for $Q:PR$. In particular $E_{\rm P}\ge E_{\rm F}$, where the
entanglement of purification $E_{\rm P}(R:F)$ is the minimum
of $S(PR)$ over purifications of the state on $RF$~\cite{thld}.

\begin{boxlemma}[A Markov state and its purification]\label{lem:hj}
Let $\Omega_{BERF}$ be pure with $I(E:R\mid B)=0$. For a
Markov decomposition on the support of $B$,
\begin{equation}
 B=\bigoplus_j L_j\otimes T_j,\qquad
 \Omega_{EBR}=\bigoplus_j q_j\mu^j_{E L_j}\otimes\nu^j_{T_jR},
\end{equation}
we have
\begin{equation}
 S(BR)-E_{\rm F}(R:F)
 \ \ge\ S(q)+\sum_jq_j S(L_j)_{\mu^j}
 \ \ge\ E_{\rm P}(B:E)\ \ge\ E_{\rm F}(B:E).
 \label{eq:markovbound}
\end{equation}
\end{boxlemma}
\begin{proof}
Such a decomposition exists by equality in strong
subadditivity~\cite[Theorem~6]{hjpw}. Up to an isometry on $F$ we may write
\begin{equation}
 |\Omega\rangle=\sum_j\sqrt{q_j}\,
   |\mu_j\rangle_{EL_jF_L}\,|\nu_j\rangle_{T_jRF_T},
\end{equation}
where the two vectors purify the corresponding block factors,
with orthogonal flags $j$ in both $F_L$ and $F_T$. The block
entropies give
\begin{equation}
 S(BRF_T)=S(q)+\sum_jq_jS(L_j)_{\mu^j},\qquad
 S(BR)-S(BRF_T)=\sum_jq_jS(T_jR)_{\nu^j}.
\end{equation}
The first quantity bounds $E_{\rm P}(B:E)$ from above by assigning
$RF_T$ to $B$ and $F_L$ to $E$. The second
bounds $E_{\rm F}(R:F)$ from above, since tracing out $B$ removes
cross terms and in each block $F_L$ is a local factor while
$E_{\rm F}(R:F_T)\le S(F_T)=S(T_jR)$. Convexity gives the result.
\end{proof}

\begin{boxproposition}[Exact optimizers]\label{prop:exact}
For each $\M$, suppose some optimal pure ensemble of $\N\otimes\M$
has $I(A:B'\mid X)_\xi=I(B:B'\mid X)_\omega$. Then $\N$ is
strongly additive.
\end{boxproposition}
\begin{proof}
Use isometries $U:A\to BE$ and $V:A'\to RF$ with $R=B'$.
For each positive-probability signal the joint state is pure and
$I(E:R\mid B)=0$. For either isometry, every pure constituent of a marginal on its
range can be pulled back to an input. Minimizing decompositions
therefore give
\begin{equation}\label{eq:efbound}
 S(\bar\omega_B)-\sum_xp_x E_{\rm F}(B:E)_x\le\chi(\N),\qquad
 S(\bar\omega_R)-\sum_xp_x E_{\rm F}(R:F)_x\le\chi(\M).
\end{equation}
It follows that
\begin{equation}
 \begin{aligned}
 \chi(\N\otimes\M)&=S(\bar\omega_{BR})-\sum_xp_x S(BR)_x\\
 &\le S(\bar\omega_B)+S(\bar\omega_R)
 -\sum_xp_x\big[E_{\rm F}(B:E)_x+E_{\rm F}(R:F)_x\big]\\
 &\le \chi(\N)+\chi(\M).
 \end{aligned}
\end{equation}
The first inequality uses subadditivity and Lemma~\ref{lem:hj},
and the second uses \eqref{eq:efbound}. Product ensembles give
the reverse bound.
\end{proof}

In particular, \eqref{eq:preserve} applied to constant sequences
of optimal pure ensembles gives strong additivity. We next turn
to the role of near equality.

\section{A local criterion for second-order optimality}\label{sec:strong}
We first eliminate the auxiliary channel in \eqref{eq:preserve}.
The resulting criterion involves only $\N$, a reference system
and measurements on the input.

\subsection{A measurement on one input}
For an ensemble $\{p_x,\xi^x_{AR}\}$ with label $X$, write
$\omega^x_{BR}=(\N\otimes\id_R)(\xi^x)$. We allow the measurement
$M_x$ on $A$ with outcome $Y$ to depend on $x$.

\begin{boxtheorem}[Equivalent measurement test]\label{thm:measure}
Condition \eqref{eq:preserve} is equivalent to the following two
statements for arbitrary finite ensembles on $AR$.
\begin{enumerate}
\item The output correlations obey
\begin{equation}
 I(XR:B)_\omega-\max_{\{M_x:A\to Y\}} I(Y:R\mid X)\le\chi(\N).
 \label{eq:ensemble-test}
\end{equation}
\item Whenever the left side tends to $\chi(\N)$, one has
$I(A:R\mid X)_\xi-I(B:R\mid X)_\omega\to0$, allowing $R$ and
$X$ to vary.
\end{enumerate}
The inequality alone is equivalent to strong additivity.
\end{boxtheorem}

\begin{proof}
If $\xi^x$ arises by applying $\M:A'\to R$ to a joint input, then
\begin{align}
 I(X:BR)_\omega-\chi(\M)
 &=I(XR:B)_\omega-I(B:R)_\omega+I(X:R)_\xi-\chi(\M)
 \label{eq:operchain}\\
 &\le I(XR:B)_\omega-I(B:R)_\omega-\max I(Y:R\mid X).
 \label{eq:operupper}
\end{align}
Indeed, performing $M_x$ before $\M$ gives an input ensemble for
$\M$ with $I(XY:R)=I(X:R)+I(Y:R\mid X)\le\chi(\M)$.
Thus item~1 implies strong additivity, since product ensembles
attain the upper bound. Nearly optimal joint ensembles then approach
equality in \eqref{eq:ensemble-test}, so item~2 gives \eqref{eq:preserve}.

Conversely, we construct an auxiliary channel for any given ensemble
on $AR$. Let $\psi^x_{ARF}$ purify $\xi^x$ and set
$\alpha_x=\psi^x_{RF}$. By the Koashi--Winter relation
\cite[Theorem~1]{kw},
\begin{equation}
 \max_{M_x} I(Y:R)_{\xi^x}=S(\xi^x_R)-E_{\rm F}(R:F)_{\alpha_x}.
 \label{eq:kw-meas}
\end{equation}
On the states supported on $\supp\alpha_x$, choose an affine
minorant of $E_{\rm F}$ tight at $\alpha_x$. Such a minorant
exists by convexity since $\alpha_x$ lies in the relative interior
of this state space. Shifting and rescaling
the finitely many supporting operators gives effects $D_x$ and
common constants $c\ge0$, $L>0$ such that
\begin{equation}
 L\Tr D_x\nu-c\le E_{\rm F}(R:F)_\nu\le S(\nu_R),
 \qquad L\Tr D_x\alpha_x-c=E_{\rm F}(R:F)_{\alpha_x}.
 \label{eq:minorant}
\end{equation}

Following the extension in~\cite[Section~5]{hs}, take $d=|R|$,
$m\ge2$ and $\lambda=L/(L+\log m)$. The channel $\M_m$ measures
the summand in the direct sum of copies of $\supp\alpha_x$ indexed
by $(x,u,i)$, $1\le u\le d^2$, $1\le i\le m$. On a state $\nu$ in
this summand it outputs $W_u\nu_R W_u^\dagger$ with probability
$1-\lambda$, where $W_u$ are the Weyl unitaries. In the other
branch it reports $i$ on success of $D_x$ and erasure on failure.
Only the branch flag and the indicated output are retained.

Use a reference output $\eta$ with the same branch probabilities,
maximally mixed in the first branch and assigning half its mass to
erasure and half uniformly to the indices in the second. Then
\begin{equation}
 \begin{aligned}
 D(\M_m(\nu)\Vert\eta)
 &\le(1-\lambda)[\log d-S(\nu_R)]
       +\lambda[1+(\log m)\Tr D_x\nu]\\
 &\le(1-\lambda)(\log d+c)+\lambda .
 \end{aligned}
 \label{eq:extension-upper}
\end{equation}
We dropped the binary entropy of the success flag and used
\eqref{eq:minorant} with $\lambda\log m=(1-\lambda)L$.
By convexity this bounds the divergence for all inputs, hence
also $\chi(\M_m)$.

Use $\psi^x_{ARF}$ as a joint signal, embedding $RF$ in summand
$Z=(x,u,i)$ with probability $p_x/(d^2m)$. Write
$\bar\omega_B=\sum_xp_x\omega^x_B$ and denote the auxiliary output
by $R_m$. Then
\begin{align}
 I(Z:BR_m)
 &\ge(1-\lambda)\Big[S(\bar\omega_B)+\log d-\sum_xp_x S(\omega^x_{BR})\Big]
       +\lambda(\log m)\sum_xp_x\Tr D_x\alpha_x
 \label{eq:extension-lower}\\
 &=(1-\lambda)\big[\log d+c+I(XR:B)_\omega-\max I(Y:R\mid X)\big].
 \label{eq:localscore}
\end{align}
In the first branch the Weyl average gives $\bar\omega_B\otimes I_d/d$.
In the second it suffices to read the independent uniform index $i$
upon success. The equality uses \eqref{eq:minorant} and \eqref{eq:kw-meas}.
Consequently,
\begin{align}
 I(Z:BR_m)-\chi(\M_m)
 &\ge (1-\lambda)\big[I(XR:B)_\omega-\max I(Y:R\mid X)\big]-\lambda,
 \label{eq:operlower}\\
 I(A:R_m\mid Z)-I(B:R_m\mid Z)
 &\ge (1-\lambda)\big[I(A:R\mid X)_\xi-I(B:R\mid X)_\omega\big].
 \label{eq:losslift}
\end{align}
For \eqref{eq:losslift}, the independent branch flag allows us to
average the losses. The first branch preserves the original loss
and the second contributes a nonnegative term.

Under strong additivity, the left side of \eqref{eq:operlower}
is at most $\chi(\N)$. Letting $m\to\infty$ proves item~1.
Under \eqref{eq:preserve}, strong additivity follows from
Proposition~\ref{prop:exact}. For a sequence approaching equality
in \eqref{eq:ensemble-test}, choose $m$ for each ensemble so that
$\lambda\to0$. By \eqref{eq:operlower} the joint Holevo deficit
then tends to zero, so \eqref{eq:preserve} and \eqref{eq:losslift}
give item~2.
\end{proof}

\subsection{The divergence radius with a reference}\label{sec:profile}
Let $\N^c$ be the complementary
channel associated with $U:A\to BE$, and let $H=-\log\sigma$.
For each input $\rho$, define
\begin{equation}
 d_B(\rho)=\chi(\N)-D(\N(\rho)\Vert\sigma),\qquad
 d_E(\rho)=\chi(\N)-\Tr H\N(\rho)+S(\N^c(\rho)).
 \label{eq:marginal-gaps}
\end{equation}
The divergence radius bound gives $d_B\ge0$. Since $d_E$ is
concave and agrees with $d_B$ on pure inputs, $d_E\ge0$ as well.

For a state $\xi_{AR}$ and a finite rank-one POVM $M$ on $A$
with classical outcome $X$, define
\begin{equation}
 F_{\N}(\xi;M)=\chi(\N)-D\big((\N\otimes\id_R)(\xi)\Vert
       \sigma\otimes\xi_R\big)+I(X:R)_{(M\otimes\id_R)(\xi)}.
 \label{eq:auxF}
\end{equation}
Set $F_*(\xi)=\max_M F_\N(\xi;M)$. Rank-one POVMs suffice by
refinement.

Let $\rho=\xi_A$. We use the same letter $\xi$ for a purification
on $ARF$ and its marginals, with the systems indicated by subscripts.
For $r_i=\Tr M_i\rho>0$, write $\xi_i=\Tr_A[(M_i\otimes I)\xi_{AR}]/r_i$
for the conditional state on $R$. We have
\begin{equation}
 \begin{aligned}
 F_\N(\xi;M)
 &=d_B(\rho)+I(X:R)-I(B:R) \\
 &=\chi(\N)-\Tr H\N(\rho)+S(BR)-\sum_i r_i S(\xi_i)\\
 &=d_E(\rho)+I(X:F)-I(E:F).
 \end{aligned}
 \label{eq:duality}
\end{equation}
Here we expanded the divergence and used $S(BR)=S(EF)$ and
conditional purity on $RF$. Maximizing and using \eqref{eq:kw-meas}
gives
\begin{equation}
 F_*(\xi)=\chi(\N)-\Tr H\N(\rho)+S(BR)-E_{\rm F}(R:F).
 \label{eq:roof}
\end{equation}

If $\N$ first measures an orthogonal input label $J$, let
$q_j$ and the subscript $j$ denote the probabilities and
conditional states. By convexity of $E_{\rm F}$ on the mixture
of the conditional $RF$ states and $I(J:BR)\ge I(J:B)$,
\begin{equation}
 S(BR)-E_{\rm F}(R:F)
 \ge \sum_j q_j\big[S(BR)_j-E_{\rm F}(R:F)_j\big]+I(J:B).
 \label{eq:selector}
\end{equation}
For orthogonal output blocks $I(J:B)=S(q)$.

\begin{boxproposition}[A radius formula for strong additivity]\label{prop:strong}
The channel $\N$ is strongly additive if and only if, for every
finite $R$ and every state $\xi_{AR}$,
\begin{equation}
 D\big((\N\otimes\id_R)(\xi)\Vert\sigma\otimes\xi_R\big)
 \ \le\ \chi(\N)+\max_{M:A\to Y} I(Y:R)_{(M\otimes\id_R)(\xi)}.
 \tag{A}\label{eq:first}
\end{equation}
\end{boxproposition}
\begin{proof}
The gap in \eqref{eq:first} is $F_*(\xi)$. By the chain rule and
separate optimization for each $x$,
\begin{equation}
 \chi(\N)-I(XR:B)_\omega+\max I(Y:R\mid X)
 =D(\bar\omega_B\Vert\sigma)+\sum_xp_x F_*(\xi^x).
 \label{eq:mean}
\end{equation}
Thus \eqref{eq:first} implies \eqref{eq:ensemble-test}.
Conversely, append an arbitrary $\xi_{AR}$ with weight $t$ to a
pure optimal ensemble tensored with a fixed reference. Its original
signals have $F_*=0$ and mean output $\sigma$. Hence
\eqref{eq:ensemble-test} gives
\begin{equation}
 0\le D\big((1-t)\sigma+t\N(\xi_A)\Vert\sigma\big)+tF_*(\xi)
     =O(t^2)+tF_*(\xi),
\end{equation}
since $\sigma$ is faithful on the output support. Letting
$t\downarrow0$ yields $F_*(\xi)\ge0$. The claim follows from
Theorem~\ref{thm:measure}.
\end{proof}

By~\cite[Proposition~2, Eq.~(42)]{shi19}, $I(J:R)$ after a channel
$A\to J$ is uniformly continuous in the input, with a modulus
depending only on $|A|$. Thus \eqref{eq:duality} gives uniform
continuity of $F_\N(\xi;M)$ and $F_*(\xi)$ independently of $R$
and $M$. Also $\inf_{\xi_A=\rho}F_*(\xi)$ is continuous in $\rho$.
Indeed, by Uhlmann's theorem, given $\xi_{AR}$ with $\xi_A=\rho$,
for sufficiently large $F$ there are purifications of $\rho'$ and
$\xi$ on $ARF$ whose trace norm distance is at most
$2\sqrt{\|\rho'-\rho\|_1}$. Trace out $F$ and take infima in both directions.

\subsection{Balanced contacts and the local criterion}\label{sec:support}
Under \eqref{eq:first}, call $\rho$ a \emph{contact} if
$\inf_{\xi_A=\rho}F_*(\xi)=0$, allowing arbitrary finite $R$.
A contact is \emph{balanced} if it occurs with positive weight in a
finite ensemble of contacts with mean output $\sigma$. Indeed, for
fixed marginals and positive weights, \eqref{eq:mean} shows that
exactly such ensembles admit extensions approaching equality in
\eqref{eq:ensemble-test}. The references can be embedded in a common
space. Let $P_\rho$ project onto $\supp\rho$.

In general we take $\mathcal P=\states(A)$. We may restrict \eqref{eq:first}
and the definition of contacts to a compact set $\mathcal P$ of
marginals containing every state supported on $\supp\pi$ for each
$\pi\in\mathcal P$, provided that at every blocklength every output
is a convex combination of outputs of pure inputs whose one-site
marginals lie in $\mathcal P$. This leaves the codes unrestricted.

\begin{boxtheorem}[A local form of the coding theorem]\label{thm:main}
Suppose \eqref{eq:first} holds whenever $\xi_A\in\mathcal P$.
Suppose further that for every balanced contact $\rho$ and all
Hermitian $X$ on $B$ and $Y$ on $E$,
\begin{equation}
 [P_\rho\N^*(X)P_\rho,\ P_\rho(\N^c)^*(Y)P_\rho]=0.
 \tag{C}\label{eq:contact}
\end{equation}
Then the expansion \eqref{eq:main} holds for every fixed
$\varepsilon\in(0,1)$ under average or maximal error. On the full
state space, \eqref{eq:first} and \eqref{eq:contact} together are
equivalent to \eqref{eq:preserve}.
\end{boxtheorem}
It suffices to test \eqref{eq:contact} on Hermitian bases.
Proposition~\ref{prop:equiv} identifies it at a contact with
\begin{equation}
 2E_{\rm P}(B:E)_{U\rho U^\dagger}=I(B:E)_{U\rho U^\dagger}.
 \label{eq:ep-contact}
\end{equation}
Proposition~\ref{prop:equivalence} proves the equivalence with
\eqref{eq:preserve}. Sections~\ref{sec:variance}
and~\ref{sec:comparison} prove the coding assertion.

For image-additive channels~\cite{tt} every block output is a mixture
of products of one-use outputs. Thus $\mathcal P$ may consist of
pure states alone, where $F_*(\xi)=d_B(\xi_A)$ and the compressed
observables are scalars.

A stronger sufficient condition for \eqref{eq:contact} is
\begin{equation}
 \rho\text{ a contact}\quad\Longrightarrow\quad
 \min\{d_B(\rho),d_E(\rho)\}=0.
 \tag{B}\label{eq:strongB}
\end{equation}
Indeed, $E_{\rm P}(B:E)\le\min\{S(B),S(E)\}$ by assigning
the purifier to either party. Under \eqref{eq:strongB} this bound
equals the lower bound in \eqref{eq:formation-sandwich} below, so
Proposition~\ref{prop:equiv} applies.

For sequences in which $R$ may vary, \eqref{eq:first} and
\eqref{eq:strongB} together are equivalent to
\begin{equation}
 F_*(\xi)\ge0,\qquad
 F_*(\xi)\to0\quad\Longrightarrow\quad
 \min\{d_B(\xi_A),d_E(\xi_A)\}\to0
 \quad(\xi_A\in\mathcal P).
 \label{eq:stable}
\end{equation}
By compactness and continuity every limiting marginal for
$F_*\to0$ is a contact. Conversely, take an infimizing sequence
at a fixed contact. The implication from \eqref{eq:strongB} to
\eqref{eq:contact} is strict. In Example~\ref{ex:discard} with $|P|,|Q|>1$,
purifying $P,Q$ separately at the maximally mixed input gives
$F_*=0$ and output $\sigma$, yet $d_B=\log|P|$ and $d_E=\log|Q|$.

\subsection{The structure of equality at a contact}\label{sec:split}

Write $\Theta=U\rho U^\dagger$. By definition \cite{thld},
\begin{equation}
 E_{\rm P}(B:E)_\Theta
   =\min_{|\Omega\rangle_{BERF}:\,\Omega_{BE}=\Theta} S(BR)_\Omega .
\end{equation}
For $d=|B||E|$, the minimum is attained with $|R|\le d$ and
$|F|\le d^2$, and $E_{\rm P}$ is continuous in $\Theta$
by~\cite[Lemma~1 and Theorem~1]{thld}.

\begin{boxproposition}[Equivalent tests at a contact]\label{prop:equiv}
At any contact $\rho$, the following six conditions are equivalent.
\begin{enumerate}
\item The commutator condition \eqref{eq:contact} at $\rho$.
\item $E_{\rm P}(B:E)_\Theta=\Tr H\N(\rho)-\chi(\N)$.
\item There is an extension with $\xi_A=\rho$ attaining equality
in \eqref{eq:first} and having $\psi_{RF}$ separable for a
purification $\psi_{ARF}$ of $\xi$.
\item $E_{\rm P}(B:E)_\Theta=E_{\rm F}(B:E)_\Theta$.
\item $2E_{\rm P}(B:E)_\Theta=I(B:E)_\Theta$.
\item Up to local isometries, $\Theta$ has the form
\begin{equation}
 \Theta_{BE}=\alpha_P\otimes|\theta\rangle\langle\theta|_{TT'}
                  \otimes\zeta_Q,\qquad B\simeq PT,\quad E\simeq T'Q ,
 \label{eq:triangle}
\end{equation}
where the identifications are on the marginal supports.
\end{enumerate}
\end{boxproposition}

\begin{proof}
Every purification of $\Theta$ on $BERF$ satisfies
\begin{align}
 \Tr H\N(\rho)-\chi(\N) &\le E_{\rm F}(B:E)\le E_{\rm P}(B:E),
 \label{eq:formation-sandwich}\\
 \Tr H\N(\rho)-\chi(\N) &\le S(BR)-E_{\rm F}(R:F).
 \label{eq:contact-purification}
\end{align}
For \eqref{eq:formation-sandwich}, pull pure decompositions of
$\Theta$ back through $U$, average the radius bound and use
\eqref{eq:ic-loss}. For \eqref{eq:contact-purification}, pull back
the purification and apply \eqref{eq:first} and \eqref{eq:roof}.

Thus 2 implies 4, and any minimizing purification under 2 has
$E_{\rm F}(R:F)=0$, giving 3. Conversely, 3 attains the lower
bound on $S(BR)$, giving 2. Under 4, applying \eqref{eq:ic-loss}
to a minimizing purification on both sides yields
$I(R:EF)=I(F:BR)=0$. Hence by purity
\begin{equation}
 2S(BR)-I(B:E)=I(R:EF)+I(F:BR)-I(R:F)=0 .
\end{equation}
This proves 5. By~\cite[Theorem~2]{zou}, 5 characterizes
purifications of $\Theta$ that are products of three bipartite
pure states up to local isometries. Tracing out the purifier gives
6, and purifying $\alpha,\zeta$ separately gives the converse.

Under 6 the support of \eqref{eq:triangle} is $UL$ for
$L=\supp\rho$. Identifying $L$ with $P\otimes Q$ gives an isometry
$W:P\otimes T\to B$ and $\tau=\theta_T$ such that
\begin{equation}
 \N(X)=W[(\Tr_Q X)\otimes\tau]W^\dagger\qquad(X\in\op(L)).
 \label{eq:subsystem}
\end{equation}
The complement transmits $Q$ with fixed ancillary noise, giving 1.

Finally assume 1. On $L$ let $\mathfrak A$ be the unital $*$-algebra
generated by the compressed receiver observables. The compressed
environment observables lie in $\mathfrak A'$, and the receiver
observables in $(\mathfrak A')'$. Applying complementary recovery
to both algebras~\cite[Theorem~5.1(3) and Eq.~(5.22)]{har} gives
$L=\bigoplus_j P_j\otimes Q_j$. Up to local isometries, $U$ acts
on each block as $|p\rangle|q\rangle\mapsto
|p\rangle|\theta_j\rangle|q\rangle$, with orthogonal blocks on
both sides. For any extension $\xi$ let $p_j,\xi^j$ denote the
block probabilities and normalized projections. Then
\begin{equation}
 F_*(\xi)\ge S(p)+\sum_j p_j F_*(\xi^j)\ge S(p)
\end{equation}
by \eqref{eq:roof}, \eqref{eq:selector} and \eqref{eq:first} on
states supported on $L$. Since $p$ depends only on $\rho$, contact
forces $S(p)=0$. Faithfulness on $L$ leaves one block.

On any product space satisfying \eqref{eq:subsystem}, the radius
bound on pure products gives $\Tr H\N(\rho)-\chi(\N)\le S(\tau)$ for
every state there, since the output depends only on $\rho_P$.
For any purification on $PQRF$,
\begin{align}
 S(BR)-E_{\rm F}(R:F)
 &= S(\tau)+S(PR)-E_{\rm F}(R:F)\ge S(\tau),
 \label{eq:local-loss}\\
 F_*(\xi)&\ge \chi(\N)-\Tr H\N(\rho)+S(\tau)
      +\frac{\log e}{2K_P^2}\|\rho_{PQ}-\rho_P\otimes\rho_Q\|_1^2\ge0 .
 \label{eq:product-contact}
\end{align}
Here we used \eqref{eq:roof} and traced out $F$ in \eqref{eq:ic-loss}.
At a contact both terms vanish, so $\Tr H\N(\rho)-\chi(\N)=S(\tau)$ and
$\rho=\rho_P\otimes\rho_Q$, even if the product space is larger
than $\supp\rho$. Purifying the factors separately attains
$S(BR)=S(\tau)$, proving 2.
\end{proof}

One can equivalently require $S_R(B:E)=I(B:E)$ at balanced
contacts, where $S_R=S(BB^*)$ in the canonical purification
$|\sqrt\Theta\rangle_{BEB^*E^*}$. By~\cite[Theorem~4]{zou}, equality
gives a sum of triangle states with locally orthogonal labels on
all three parties. Tracing out the purifier gives mutually
orthogonal blocks of form \eqref{eq:triangle} on both sides,
which implies \eqref{eq:contact}. Conversely,
\eqref{eq:triangle} gives $S_R=I=2S(\tau)$.

\subsection{Equivalence with the data processing condition}
Assume \eqref{eq:first} on the allowed marginals. Write
\begin{equation}
 a(\rho)=\chi(\N)-\Tr H\N(\rho)+E_{\rm P}(B:E)_{U\rho U^\dagger},\qquad
 \mathcal G_0=\{\rho\in\mathcal P:a(\rho)=0\}.
 \label{eq:agood}
\end{equation}
The continuous function $a$ is nonnegative by
\eqref{eq:formation-sandwich}. A minimizer for $E_{\rm P}$ in \eqref{eq:roof} shows
that every $\rho\in\mathcal G_0$ is a contact. Thus by
Proposition~\ref{prop:equiv}, \eqref{eq:contact} requires precisely
that all balanced contacts lie in $\mathcal G_0$. We now control
extensions of such marginals uniformly in the reference dimension.

\begin{boxlemma}[Near equality on a split support]\label{lem:two-side}
Suppose $\xi_A\to\rho_0\in\mathcal G_0$ and $F_*(\xi)\to0$.
Project a purification onto $L=\supp\rho_0=P\otimes Q$ and
normalize, at cost $o(1)$ in trace norm. On the projected state
we have the two limits
\begin{equation}
 \|\xi_{PQF}-\alpha\otimes\xi_{QF}\|_1\to0,\qquad
 \|\xi_{QPR}-\zeta\otimes\xi_{PR}\|_1\to0,
 \label{eq:two-dec}
\end{equation}
where $\rho_0=\alpha\otimes\zeta$. Up to isometries on $R$,
the original $\xi_{AR}$ is $o(1)$ from a state
\begin{equation}
 \Psi_{P R_1}\otimes\zeta_Q\otimes\lambda_{R_2},
 \qquad \Psi\ \text{pure},\quad \Psi_P=\alpha .
 \label{eq:model}
\end{equation}
Conversely, \eqref{eq:two-dec} and projection success tending to one
suffice for this approximation. Every model \eqref{eq:model}
has $F_*=0$.
\end{boxlemma}
\begin{proof}
The projection succeeds with probability tending to one, so
$F_*\to0$ also holds after projection. Since
$\Tr H\N(\rho_0)-\chi(\N)=S(\tau)$, Eqs.~\eqref{eq:roof} and
\eqref{eq:local-loss} give $S(PR)-E_{\rm F}(R:F)\to0$.
Applying \eqref{eq:ic-loss} on both sides gives \eqref{eq:two-dec}
since the $P,Q$ marginals converge to $\alpha,\zeta$.

By Uhlmann's theorem the first limit in \eqref{eq:two-dec} alone
makes the purification $o(1)$ from a product of a fixed
purification $\Psi_{PR_1}$ of $\alpha$ and one of $\xi_{QF}$ on
$QFR_2$, after an isometry on $R$. Tracing out $PR_1$ in the
second limit makes the $QR_2$ marginal $o(1)$ from
$\zeta\otimes\lambda_{R_2}$, where $\lambda$ is the $R_2$ marginal.
This gives \eqref{eq:model}.

On the model, the conditional states on $R$ are $q_i\otimes\lambda$
with $\sum_i r_iq_i=\Psi_{R_1}$. Since $S(BR)=S(\tau)+S(\lambda)$,
\eqref{eq:duality} gives
\begin{equation}
 F_\N(\xi;M)=-\sum_i r_i S(q_i).
 \label{eq:childloss}
\end{equation}
Product rank-one measurements on $P,Q$ make every $q_i$ pure
and attain zero. This proves the last assertion.
\end{proof}

\begin{boxproposition}[Data processing and the local conditions]\label{prop:equivalence}
On the full input space, \eqref{eq:preserve} is equivalent to
\eqref{eq:first} together with \eqref{eq:contact}.
\end{boxproposition}
\begin{proof}
Write $L(\xi)=I(A:R)_\xi-I(B:R)_{(\N\otimes\id)(\xi)}$.
This loss lies in $[0,2\log|A|]$ and is uniformly continuous
independently of $R$ by Section~\ref{sec:profile}.

Assume \eqref{eq:first} and \eqref{eq:contact}. By
Proposition~\ref{prop:strong} and Theorem~\ref{thm:measure}
it remains to prove item~2 of that theorem. For ensembles approaching
equality in \eqref{eq:ensemble-test}, the mean output tends to
$\sigma$ and the mean $F_*$ tends to zero by \eqref{eq:mean}.
Carath\'eodory's theorem reduces each ensemble to at most
$|B|^2+2$ signals preserving both means and the mean loss.
Along any subsequence pass to a further subsequence with
convergent weights and input marginals. Each signal with positive
limiting weight has $F_*\to0$, so its limiting marginal is a
contact by continuity. The limiting ensemble witnesses balance,
hence these marginals belong to $\mathcal G_0$. By
Lemma~\ref{lem:two-side} and uniform continuity their losses tend
to zero, since both mutual informations equal $2S(\alpha)$ on
\eqref{eq:model}. Boundedness handles the vanishing weights,
proving item~2.

Conversely, \eqref{eq:preserve} implies \eqref{eq:first} by
Propositions~\ref{prop:exact} and~\ref{prop:strong}. In any
ensemble of contacts with positive weights and mean output
$\sigma$, choose extensions with $F_*\to0$. By \eqref{eq:mean}
and Theorem~\ref{thm:measure}, $L\to0$ on average and hence for
each member.

Fix one member $\rho$ and its extensions $\xi_k$ on $AR_k$.
Since $U\rho U^\dagger$ is fixed, the universal recovery bound
in Proposition~\ref{prop:readings} gives a single channel
$\mathcal D:B\to A$ such that $T=\mathcal D\N$ fixes $\rho$ and
$\|((T-\id_A)\otimes\id_{R_k})(\xi_k)\|_1\to0$.
Let $\Pi$ be a limit point of
$\Pi_m=m^{-1}\sum_{j=0}^{m-1}T^j$. Then $T\Pi=\Pi$ by telescoping,
and $\Pi(\rho)=\rho$. With $\widehat\xi_k=(\Pi\otimes\id_{R_k})(\xi_k)$,
\begin{equation}
 \limsup_k\|\xi_k-\widehat\xi_k\|_1
 \le \sum_{i,j=1}^{|A|}\|(\Pi_m-\Pi)(|i\rangle\langle j|)\|_1
 \longrightarrow0
\end{equation}
along the chosen subsequence of $m$. Indeed, each fixed power of
$T$ approximately fixes $\xi_k$ by contractivity, and each $R_k$ block
$\langle i|\xi_k|j\rangle$ has trace norm at most one.

Thus $\widehat\xi_k$ has marginal $\rho$ and is exactly recovered,
so $L(\widehat\xi_k)=I(E:R_k\mid B)=0$ after $U$.
Lemma~\ref{lem:hj}, \eqref{eq:roof} and uniform continuity give
\begin{equation}\label{eq:correct}
 0\le a(\rho)\le F_*(\widehat\xi_k)\longrightarrow0 .
\end{equation}
This proves \eqref{eq:contact}.
\end{proof}

Propositions~\ref{prop:exact} and~\ref{prop:equivalence} reduce
Theorem~\ref{thm:public} to the coding assertion of
Theorem~\ref{thm:main}. In the next two sections we therefore
assume \eqref{eq:first} and \eqref{eq:contact} on $\mathcal P$.

\Needspace{12\baselineskip}

\section{Local variance and the choice of measurement}\label{sec:variance}
We first identify the variance at a balanced contact. We then
show how to choose a measurement so that the first-order loss
controls the error in the variance comparison of
Section~\ref{sec:comparison}.

\subsection{Variance and continuity of the local terms}
\begin{boxlemma}[Variance on a contact support]\label{lem:private-form}
Let $\rho\in\mathcal G_0$, with notation as in \eqref{eq:triangle}
and \eqref{eq:subsystem}. Then $\Tr H\N(\cdot)-\chi(\N)$ is constant and equal to
$S(\tau)$ on the states supported on $L=\supp\rho=P\otimes Q$.
The pure inputs in $L$ with peripheral outputs are exactly the
product vectors across $P:Q$. There is a continuous function $v$
on $\mathcal G_0$ such that for \emph{every} pure decomposition
$\rho=\sum_j t_j P_j$ into such inputs,
\begin{equation}
 v(\rho)=\sum_j t_j V(\N(P_j)\Vert\sigma).
\end{equation}
At least one such decomposition always exists.
\end{boxlemma}
\begin{proof}
The proof of Proposition~\ref{prop:equiv} gives
$\Tr H\N(\cdot)-\chi(\N)\le S(\tau)$ throughout $L$, with equality at
$\rho=\alpha\otimes\zeta$, hence throughout by affinity and full
support. The output entropy is $S(\tau)$ plus the entropy of the
$P$ marginal. This characterizes the peripheral pure inputs and
diagonalizing both factors gives the required decomposition.

With $Z=(H-\chi(\N)I_B)W+W(I_P\otimes\log\tau)$ we obtain
\begin{align}
 \Tr_T[(I_P\otimes\tau)W^\dagger HW]&=(\chi(\N)+S(\tau))I_P,
 \label{eq:private-form}\\
 \Tr_T[(I_P\otimes\tau)W^\dagger Z]&=0,\qquad
 v(\rho)=\Tr[(\alpha\otimes\tau)Z^\dagger Z].
 \label{eq:private-variance}
\end{align}
The first line evaluates the constant expectation on unit vectors
of $P$. It gives the vanishing partial trace in the second line.
For a pure product, Eq.~\eqref{eq:var} gives the last expression
with $\alpha$ replaced by the pure $P$ marginal, whose logarithm
vanishes on its support. Averaging proves independence of the
decomposition. Thus the graph of $v$ is the compact convex hull
of $(P_j,V(\N(P_j)\Vert\sigma))$ over pure inputs with peripheral
outputs, restricted to first coordinates in the closed set
$\mathcal G_0$. Compactness of the graph proves continuity.
\end{proof}

Extend $v$ continuously to a bounded nonnegative function on all
inputs by the Tietze extension theorem. Let
$\omega=(\N\otimes\id_R)(\xi_{AR})$, $\beta=\xi_R$, and let a
rank-one POVM $M$ on $A$ give probabilities $r_i$ and states
$\rho_i$ on $R$. The Gaussian comparison uses a difference of
second moments and a correction for the spectral measurement
in Section~\ref{sec:noncomm-shift}. Writing $R_y(P)=P(P+yI)^{-1}$
for $P\ge0$ on $BR$, $y>0$, define for $D\in\op(R)$
\begin{align}
 \mathcal V(\xi,M)
   &=\Tr\omega(\log\omega+H-\log\beta-\chi(\N))^2
       -\sum_i r_i\Tr\rho_i(\log\rho_i-\log\beta)^2 ,
 \label{eq:dual-var}\\
 \mathcal K_H(P,D)
   &=\int_0^\infty\Tr H R_y(P)D R_y(P)\,dy-\Tr HDP .
 \label{eq:dual-clock}
\end{align}
Both terms are invariant under isometries on $R$, extending $D$
by zero. By scaling and $\int_0^\infty R_y(P)^2\,dy=P$,
$\mathcal K_H$ is homogeneous in $P$, vanishes for $[D,P]=0$ and
has modulus at most $2\|H\|_\infty\|D\|_\infty\Tr P$.

\emph{Spectral measures.}
For $A,D\ge0$ with $\supp A\subseteq\supp D$, denote their spectral
projections at $2^\lambda,2^\nu>0$ by $P_\lambda,Q_\nu$.
All powers at zero are set to zero. For Hermitian $J$ commuting
with $D$, put
\begin{equation}
 \mu_J[A,D](\lambda,\nu)=2^\lambda\Tr J Q_\nu P_\lambda,\qquad
 \mu[A,D]=\mu_I[A,D],\qquad z=\lambda-\nu.
\end{equation}
Since $Q_\nu P_\lambda Q_\nu\ge0$,
$|\mu_J|\le\|J\|_\infty\mu$. The measure $\mu$ has mass $\Tr A$
and for states agrees with~\cite[Lemma~3]{li}. Spectral expansion gives
\begin{align}
 \int z^j\,d\mu &=\Tr A(\log A-\log D)^j\quad(j=1,2),\\
 \int 2^{-az}\,d\mu &=\Tr A^{1-a}D^a,\qquad
 \int 2^{|z|}\,d\mu\le\Tr AD^{-1}A+\Tr D .
\end{align}
For $j=2$ the cross terms agree by cyclicity. The last bound
uses $2^{|z|}\le 2^z+2^{-z}$.

For a finite signed measure with $\int 2^{|z|}\,d|\mu|\le K$, put
$f(a)=\int 2^{-az}\,d\mu$. For $0<\eta\le1$,
\begin{equation}
 |f(1/2+it)|\le\eta(1+|t|)\quad(t\in\mathbb R)
 \quad\Longrightarrow\quad
 |f^{(j)}(0)|=O(\sqrt\eta)\quad(j=0,1,2).
 \label{eq:three-lines}
\end{equation}
Apply the three-lines theorem to $f(a)/(1-a)$ on
$-1\le\Re a\le1/2$. The boundary bounds $K$ and $O(\eta)$ give
$O(\sqrt\eta)$ on $|a|=1/4$, so Cauchy's estimates apply.
The moments are $\int z^j\,d\mu=(-\log e)^j f^{(j)}(0)$.
The implication also holds for bounds in weighted mean absolute
value over finite families. Indeed, apply the estimate to
$\sum_i p_i\operatorname{sgn}(f_i^{(j)}(0))\mu_i$ for each $j$.

\begin{boxlemma}[Continuity of the local terms]\label{lem:dual-moments}
For $X,Y\ge0$ with $\supp X\subseteq\supp Y$, the moments
$L_j(X,Y)=\Tr X(\log X-\log Y)^j$, $j=1,2$, are bounded and uniformly continuous in
both arguments in trace norm, independently of dimension, whenever
\begin{equation}
 \Tr XY^{-1}X+\Tr Y\le K .
 \label{eq:pair-bound}
\end{equation}
In particular $\mathcal V$ is bounded and uniformly continuous in
$\xi$, uniformly over the reference dimension and the common
rank-one measurement. The functional $\mathcal K_H(P,D)$ is uniformly
continuous in $P$ for bounded $\Tr P,\|H\|_\infty,\|D\|_\infty$.
\end{boxlemma}
\begin{proof}
For $P,Q\ge0$ we have
\begin{equation}
 \int_0^\infty\|R_y(P)-R_y(Q)\|_2^2\,dy
 \le\tfrac43\|\sqrt P-\sqrt Q\|_2^2\le\tfrac43\|P-Q\|_1 .
 \label{eq:kernel-L2}
\end{equation}
The map $x\mapsto R_y(x^2)$ on $[0,\infty)$ is $2/\sqrt3$-Lipschitz
into $L^2(dy)$ since $\int_0^\infty[2xy/(x^2+y)^2]^2\,dy=4/3$
for $x>0$, with continuity at zero. Sum the squared bound in the
two eigenbases. For $U=\sqrt P-\sqrt Q$, pairing $P-Q$ with
$\operatorname{sgn}U$ gives $\Tr |U|(\sqrt P+\sqrt Q)\ge\Tr U^2$
in the eigenbasis of $U$. This proves Eq.~\eqref{eq:kernel-L2}
and hence continuity of $\mathcal K_H$ by Cauchy--Schwarz and
$\int_0^\infty\|R_y(P)\|_2^2\,dy=\Tr P$.

Similarly the scalar Lipschitz bound for $x^{1+2it}$ gives
\begin{equation}
 \|P^{1/2+it}-Q^{1/2+it}\|_2
 \le (1+2|t|)\|\sqrt P-\sqrt Q\|_2 .
\end{equation}
Thus for two pairs at total trace norm distance $\epsilon$,
Cauchy--Schwarz gives a difference $O((1+|t|)\sqrt\epsilon)$ between
their transforms $\Tr X^{1-a}Y^a$ at $a=1/2+it$, by varying one
factor at a time and using $\Tr X,\Tr Y\le K$. The exponential
moment bound gives boundedness of $L_j$ and Eq.~\eqref{eq:three-lines}
applied to the difference gives continuity with error $O(\epsilon^{1/4})$.

For Eq.~\eqref{eq:dual-var} apply this to the pairs
\begin{equation}
 (\omega,2^{\chi(\N)}\sigma\otimes\beta),\qquad
 \left(\bigoplus_i r_i\rho_i,\ \bigoplus_i r_i\beta\right).
\end{equation}
Both depend uniformly continuously on $\xi$ by trace norm
contractivity and the triangle inequality. For the first,
$\omega\le |B|I_B\otimes\beta$ by pinching and $\sigma$ is faithful.
For the second, $r_i\rho_i\le(\Tr M_i)\beta$ gives
$\sum_i r_i\Tr\rho_i^2\beta^{-1}\le\sum_i\Tr M_i=|A|$.
Thus Eq.~\eqref{eq:pair-bound} holds uniformly.
\end{proof}

\subsection{Cancellation of the extra fluctuations}
\begin{boxlemma}[Cancellation for near-optimal measurements]\label{lem:dual-cancel}
For arbitrary sequences of states and rank-one measurements, if
$\xi_A\in\mathcal P$ and
\begin{equation}
 a(\xi_A)+ F_*(\xi)+[F_*(\xi)-F_\N(\xi;M)]\to0 ,
 \label{eq:dual-cases}
\end{equation}
then
\begin{equation}
 \mathcal V(\xi,M)-v(\xi_A)\to0,\qquad
 \sup_{\|D\|_\infty\le1}|\mathcal K_H(\omega,D)|\to0 .
\end{equation}
\end{boxlemma}
\begin{proof}
The three terms in Eq.~\eqref{eq:dual-cases} are nonnegative.
By compactness it suffices to consider $\xi_A\to\rho_0\in\mathcal G_0$.
Lemmas~\ref{lem:two-side} and~\ref{lem:dual-moments} allow us to
replace $\xi$ by Eq.~\eqref{eq:model}, extending $D$ by zero
under the isometry. For the same $M$, $F_\N(\xi;M)\to0$ still
holds by uniform continuity.

On the model, $\beta=\gamma\otimes\lambda$ with $\gamma=\Psi_{R_1}$
and $\rho_i=q_i\otimes\lambda$. Since $\sum_i r_i S(q_i)\to0$
by Eq.~\eqref{eq:childloss}, $\sum_i r_i\Tr q_i(\log q_i)^2\to0$
by compactness on the fixed support of $\gamma$ and continuity
at pure states. Writing $\Psi$ also for the rank-one projector,
put $Y=\Psi\otimes\sqrt\tau\otimes\sqrt\lambda$. Then $\omega=WYY^\dagger W^\dagger$. The two moments in
Eq.~\eqref{eq:dual-var}, in reverse order, reduce to
\begin{align}
 \sum_i r_i\Tr q_i(\log q_i-\log\gamma)^2
 &=\Tr\gamma(\log\gamma)^2+o(1),\\
 \|ZY-W(\log\gamma)Y\|_2^2
 &=v(\rho_0)+\Tr\gamma(\log\gamma)^2 .
\end{align}
Here $\log\lambda$ cancels in both lines and
$(\log\omega)WY=W(\log\tau+\log\lambda)Y$ by purity of $\Psi$.
The first line uses
$\sum_i r_iq_i=\gamma$ and Cauchy--Schwarz for the cross term.
In the second, tracing $T$ against $\tau$ eliminates the cross
term by Eq.~\eqref{eq:private-variance}. Subtraction and continuity
of $v$ give the first claim.

Set $X=\Psi\otimes\lambda$ and
$\overline H=\Tr_T[(I_P\otimes\tau)W^\dagger HW]$. Then
\begin{equation}
 \mathcal K_H(\omega,D)
 =\int_0^\infty\Tr\overline H R_t(X)D R_t(X)\,dt
 -\Tr\overline H DX=0 .
\end{equation}
In each block of eigenvalue $d>0$ of $\tau$, substitute $y=d\,t$
so that $R_y(dX)=R_t(X)$, using that $D$ acts only on $R$.
The second equality follows from $\int_0^\infty R_t(X)^2\,dt=X$
since $\overline H$ is scalar by Eq.~\eqref{eq:private-form}.
\end{proof}

\subsection{A common perturbation of the center}\label{sec:slow}
The same reference state must serve every message, whereas the
measurement may depend on the input marginal $\pi\in\mathcal P$.
Reweighting the reference can change this marginal to $\xi_A$,
so we must account for the change in outcome probabilities.
For $\xi$ supported on $\supp\pi\otimes R$, write $\beta=\xi_R$,
$p=M(\pi)$, $r=M(\xi_A)$ and put
\begin{align}
 \mathfrak d_\N(\xi;M,\pi)
 &=F_\N(\xi;M)+D(r\Vert p)\label{eq:add-penalty}\\
 &=\chi(\N)-D\big((\N\otimes\id_R)(\xi)\Vert\sigma\otimes\beta\big)
   +D\big((M\otimes\id_R)(\xi)\Vert M(\pi)\otimes\beta\big),
 \label{eq:corrected-g}\\
 T(\xi,\pi)&=\|\xi_A-\pi\|_1+a(\pi)+F_*(\xi).
 \label{eq:T}
\end{align}
Expanding the last divergence in the outcome basis gives
Eq.~\eqref{eq:add-penalty}. The penalty $T$ is bounded and
nonnegative.

\begin{boxlemma}[One perturbation for all nominal inputs]\label{lem:slow}
There are $L_N\to\infty$, $1\le L_N\le N^{1/8}$, and Hermitian
$J_N$ on $B$ with $\|J_N\|_\infty\le t_N$ such that the
following holds. Set
\begin{equation}
 \delta=N^{-1/2},\quad s_N=\delta L_N,\quad
 t_N=\delta^{3/4}.
 \label{eq:scales}
\end{equation}
For every $\pi\in\mathcal P$ and finite bound
$D_0$ there is a finite rank-one POVM $M$ on $A$ satisfying
\begin{equation}
 \mathfrak d_\N(\xi;M,\pi)+\Tr J_N[\N(\xi_A)-\sigma]
 \ge s_N T(\xi,\pi)-e_N,\qquad e_N=O(\delta/L_N^2)
 \label{eq:slow}
\end{equation}
for every $\xi$ supported on $\supp\pi\otimes R$ with $|R|\le D_0$.
Only $M$ may depend on $\pi,D_0$.
\end{boxlemma}
\begin{proof}
\emph{Averaging over states.}
For a fixed pair $(\pi,D_0)$ consider a finite list of allowed
states $\xi^j$ with weights $w_j$, embedding all reference systems
in a common space of dimension $D_0$. Write $\mathbb E$ for their average,
$\Xi=\sum_jw_j\xi^j\otimes|j\rangle\langle j|_D$ and $\rho=\Xi_A$.
Averaging Eq.~\eqref{eq:corrected-g} over the flag gives
\begin{equation}
 \mathbb E\,\mathfrak d_\N(\xi^j;M,\pi)
 =F_\N(\Xi;M)+D(M\rho\Vert M\pi).
 \label{eq:flag}
\end{equation}
Put $z=\N(\rho)-\sigma$, $b=\mathbb E\,T(\xi^j,\pi)$ and
$g=\sup_M\mathbb E\,\mathfrak d_\N(\xi^j;M,\pi)$.
Then $g\ge F_*(\Xi)\ge0$ since $\supp\rho\subseteq\supp\pi$
implies $\rho\in\mathcal P$.

Suppose $g\to0$ and $\rho\to\rho_0$ with $\rho_0$ a balanced
contact. Then $\rho_0\in\mathcal G_0$. On $L=\supp\rho_0=P\otimes Q$
take a product of rank-one informationally complete POVMs,
completed by a basis on $L^\perp$. For this measurement $M$,
Lemma~\ref{lem:two-side}, Eq.~\eqref{eq:childloss} and continuity
give $F_\N(\Xi;M)\to0$. Thus $M\pi\to M\rho_0$ by Eq.~\eqref{eq:flag}
and Pinsker's inequality. Every limit of $\pi$ is supported on
$L$ by the complementary outcomes, so $\pi\to\rho_0$.

Purify $\Xi$ with a second copy of the label in the purifier.
Apply \eqref{eq:two-dec} to the projection onto $L$ before
normalization. Both sides of each difference scale by the same
success probability. Each difference retains one copy of the label
and is block diagonal, so its trace norm is the weighted mean of
the norms for the projected signals. Hence both errors and the projection
failure tend to zero in probability under $w_j$. Normalizing thus
costs $o(1)$ in probability, as does the projection itself by the
pure-state trace distance formula. Tracing out $F$ in the first difference and $PR$ in the second
gives $\xi_A^j\to\rho_0$ in probability. The converse in
Lemma~\ref{lem:two-side} and continuity now give $F_*(\xi^j)\to0$
in probability. Since
$a(\rho_0)=0$, boundedness now gives $b\to0$.

\emph{A common perturbation.}
For finite mixtures of lists with varying $(\pi,D_0)$ denote
means by bars. We claim $\bar b\to0$ if $\bar z,\bar g\to0$.
By Carath\'eodory's theorem we need only boundedly many
triples $(z,g,b)$.
Pass to subsequences with convergent weights and marginals.
Each term of positive limiting weight has $g\to0$, so its limiting
marginal is a contact by Section~\ref{sec:profile}. These contacts
are balanced since their mean output is $\sigma$. Thus $b\to0$
for each such term, and $b$ is bounded for the remaining terms.

For each fixed integer $l\ge1$, all mixtures therefore satisfy
for sufficiently large $N$
\begin{equation}
 \bar g+t_N\|\bar z\|_1-\delta l\,\bar b\ge-\delta/l^2 .
\end{equation}
Indeed a violating sequence would have $\bar b>l^{-3}$ but
$\bar g,\bar z\to0$ since $\delta/t_N\to0$. Choose $l=L_N\to\infty$
slowly enough to retain this bound and $l\le N^{1/8}$.

For any finite set of constraints in Eq.~\eqref{eq:slow},
vary a common $J$ in the prescribed ball and one POVM per pair
$(\pi,D_0)$. The vectors of left sides minus $s_N T$ form a convex
set by randomizing POVMs and retaining the choice in the outcome.
For any probability weights on the constraints, group them by pair.
The supremum of the weighted sum is exactly the preceding left
side by trace norm duality and independent optimization within
each group. Thus some vector exceeds $-2\delta/l^2$ throughout,
since separation from this open upper orthant would give
contradictory nonnegative weights after normalization.

For each finite family take the closure of the set of $J$ for
which all its constraints are jointly feasible at this threshold.
These closed sets have the finite intersection property in a
compact ball. Choose $J_N$ in their intersection. Approximating it
by a feasible $J$ costs at most $\delta/l^2$, since $\|z\|_1\le2$. For each pair take a finite
net of states, padding $R$ to $D_0$. The bound extends to all
states with another $\delta/l^2$ of slack. By Section~\ref{sec:profile}, only $D(r\Vert p)=\sum_{p_i>0}p_i f(r_i/p_i)$
needs uniform continuity in $\xi$ over $M$. Here $f(x)=x\log x$
is continuous at zero and the ratios are bounded and Lipschitz
with constant $\|\pi^{-1}\|_\infty$ since
$p_i\ge\Tr(P_\pi M_i)/\|\pi^{-1}\|_\infty$ on the support.
\end{proof}

\section{Gaussian comparison and the coding converse}\label{sec:comparison}
Proposition~\ref{prop:onestep} compares each codeword with the
conditional codewords obtained by measuring its first input.
Two estimates will allow us to expand a smooth test to second order
even when the output and the reference state do not commute.

\subsection{Purifications and smooth test functions}
We identify a purification on $BE$ with its coefficient matrix $Z$
in fixed bases, with rows indexed by $B$. The marginals are
$ZZ^\dagger$ and $(Z^\dagger Z)^{\mathsf T}$, respectively. We call
the current codeword the parent, the remaining sites the suffix,
and the conditional codewords the children.

For $\eta>0$ let $F$ be any translate of
$F_\eta(s)=\tfrac12+\pi^{-1}\arctan(s/\eta)$ convolved with a
centered Gaussian of arbitrary variance, including zero.
For fixed $\eta$, the bounds $0<F'\le K$ and
$|F''|+|F^{(3)}|\le K F'$ follow by differentiation and persist
under convolution. Thus for small fixed $c>0$,
\begin{equation}
 W_\pm=\tfrac12(F'\pm cF'')\ge F'/4,\qquad |W_\pm'|\le K' W_\pm .
\end{equation}
All estimates below are uniform in the translations as $\delta\downarrow0$.

\subsection{Spectral comparison with a common suffix}\label{sec:suffix-transfer}
We will expand the parent and child tests about the same suffix
spectrum and absorb the resulting weights into their states.
For a finite family of pairs $(A_i,D_i)$ as in
Section~\ref{sec:variance}, let $\mathbb E_p$ denote averaging with
probabilities $p_i$, suppressing indices inside the expectation.
With $z=\lambda-\nu$, assume
\begin{equation}
 \mathbb E_p\int 2^{|z|}\,d\mu[A,D]\le
 \mathbb E_p\left[\Tr AD^{-1}A+\Tr D\right]\le K.
 \label{eq:suffix-exp}
\end{equation}
As in Lemma~\ref{lem:dual-moments}, if $\Tr\beta\le1$, a parent
$A$ with $\Tr_B A=\beta$ satisfies this with $D=I_B\otimes\beta$
and $K=2|B|$. For children with $\Tr A_i\le1$, $D_i=\beta$ and
$A_i\le c_i\beta$, it suffices that $\sum_i p_i c_i\le K-1$,
since $A_i\beta^{-1}A_i\le c_i A_i$.

\Needspace{14\baselineskip}
\begin{boxlemma}[Reweighting the suffix]\label{lem:suffix-transfer}
Suppose \eqref{eq:suffix-exp} holds. For each pair let $J$ be
Hermitian with $[J,D]=0$ and $\|J\|_\infty\le K$.
Let $g>0$ be differentiable on $\mathbb R$ with
$\|g\|_\infty\le K$ and
$\|g'\|_\infty+\|(\log g)'\|_\infty\le K\delta$ for $0<\delta<1$.
Put $w=g^2$, $G=g(\log D)$, $A_g=GAG$ and $D_g=G^2D$. Then
\begin{equation}
 0\le\mathbb E_p\left[
  \int w(\nu)z\,d\mu[A,D]-\Tr A_g(\log A_g-\log D_g)
                  \right]\le O(\delta^2).
 \label{eq:suffix-entropy}
\end{equation}
For $j=0,1,2$ one has
\begin{equation}
 \mathbb E_p\left|
  \int w(\nu)z^j\,d\mu_J[A,D]-
  \int z^j\,d\mu_J[A_g,D_g]\right|=O(\sqrt\delta).
 \label{eq:suffix-moments}
\end{equation}
The constants are independent of the dimensions, probabilities and
translations of the weight, subject only to the stated bounds.
\end{boxlemma}
\begin{proof}
For $A\ne0$ put $X=G\sqrt A$, $Y=X^\dagger X$ and $Y_0=A w(\log A)$,
the latter two on $\supp A$. Since $XX^\dagger=A_g$, we obtain
\begin{equation}
 \begin{aligned}
 \Delta&:=\int w(\nu)z\,d\mu[A,D]-\Tr A_g(\log A_g-\log D_g)\\
       &=\Tr AG^2\log G^2-\Tr Y(\log Y-\log A)\ge0 .
 \end{aligned}
\end{equation}
Indeed, in an eigenbasis of $D$ let $a_k=\langle k|A|k\rangle$
and $G^2|k\rangle=w_k|k\rangle$. Preparing
$\sqrt A|k\rangle/\sqrt{a_k}$ maps $(a_kw_k)_k,(a_k)_k$ to $Y,A$,
omitting zero terms. Data processing gives the inequality as the
trace corrections in \eqref{eq:relative} cancel. Conversely,
\begin{equation}
 \begin{aligned}
 \Delta+D(Y\Vert Y_0)
 &=\int D\big(w(\nu)\Vert w(\lambda)\big)\,d\mu[A,D]\\
 &\le\int(w(\nu)-w(\lambda))(\log w(\nu)-\log w(\lambda))\,d\mu[A,D]\\
 &\le K'\delta^2\int z^2\,d\mu[A,D].
 \end{aligned}
\end{equation}
The first line uses $\log Y_0=\log A+\log w(\log A)$ and
\eqref{eq:relative} for scalars. The inequalities follow from
nonnegativity of the reverse divergence and the derivative bounds. Averaging gives
\eqref{eq:suffix-entropy} by \eqref{eq:suffix-exp}.

For \eqref{eq:suffix-moments} apply \eqref{eq:three-lines} to
the difference of the two signed measures on $z$.
By $|\mu_J|\le K\mu$, both satisfy the exponential bound in average.
For the tilted pair use $\Tr D_g\le K^2\Tr D$ and
$\Tr A_g D_g^{-1} A_g=\Tr G^2 AD^{-1}A\le K^2\Tr AD^{-1}A$.

At $a=1/2+it$ the tilted transform is $\Tr J D_g^a(XX^\dagger)^{1-a}$.
Replacing $X$ by $X_0=\sqrt{Y_0}$ costs $O((1+|t|)\delta)$
in average absolute value. Indeed
\begin{equation}
 \mathbb E_p\|X-X_0\|_2^2
 =\mathbb E_p\int |g(\nu)-g(\lambda)|^2\,d\mu[A,D]=O(\delta^2).
\end{equation}
Apply the scalar Lipschitz bound $1+2|t|$ for $|x|^{1-2it}$
in the two eigenbases of the Hermitian dilations
$\left(\begin{smallmatrix}0&X\\X^\dagger&0\end{smallmatrix}\right)$
of $X,X_0$, extending $X_0$ by zero. The upper left blocks of the resulting functions are
$(XX^\dagger)^{1-a},Y_0^{1-a}$, so the estimate follows by
Cauchy--Schwarz and $\|D_g^a\|_2^2=\Tr D_g$.

The resulting transform equals
\begin{equation}
 \int 2^{-az} g(\nu)g(\lambda)
       \left(\frac{w(\nu)}{w(\lambda)}\right)^{it}\,d\mu_J[A,D].
\end{equation}
Replacing the factor after $2^{-az}$ by $w(\nu)$ costs at most
$K'(1+|t|)\delta |z|$ pointwise in that factor. Since
$2^{-z/2}|z|\le K'\,2^{|z|}$, \eqref{eq:suffix-exp} gives the
required transform bound with $\eta=O(\delta)$.
\end{proof}

\subsection{A smooth spectral measurement}
\label{sec:noncomm-shift}
Let $H=\sum_h h\Pi_h$ and $H_{\rm s}$ be Hermitian operators
on the first site and the suffix, respectively. For a normalized purification matrix $Z$ and a centered
Cauchy density $f$ of fixed positive width, put
\begin{equation}
 \begin{aligned}
 Y&=f(t-\delta H_{\rm s})^{1/2}Z,\qquad G=Y^\dagger Y,\\
 G_+&=Z^\dagger f(t-\delta H_{\rm s}-\delta H)Z,\qquad
 D(t)=(\log f)'(t-\delta H_{\rm s}).
 \end{aligned}
\end{equation}
We restrict all Gram matrices and their resolvents to $(\ker Z)^\perp$.

\Needspace{11\baselineskip}
\begin{boxlemma}[Smooth spectral measurement]\label{lem:clock}
Write $F'=\sum_j w_j$ as a fixed finite sum of positive weights
with $|w_j'|\le K w_j$, for instance $W_+,W_-$.
For $P_j=Y w_j(u+t+\delta\log G)Y^\dagger$ we have
\begin{equation}
 \begin{aligned}
 &\int\Tr G_+ F(u+t+\delta\log G_+)\,dt\\
 &\quad=\sum_h\int\Tr Y^\dagger\Pi_h Y F(u+t+\delta\log G+\delta h)\,dt\\
 &\qquad+\delta^2\sum_j\int\mathcal K_H(P_j,D(t))\,dt+O(\delta^3).
 \end{aligned}
 \label{eq:noncomm-shift}
\end{equation}
The estimate is uniform in $H_{\rm s}$, the suffix dimension, $Z$
and $F$ for fixed $K$, local dimension, smoothing widths and bound
on $\|H\|_\infty$.
\end{boxlemma}
\begin{proof}
Split the leading $G_+$ over the projections $\Pi_h$ and substitute
$t+\delta h$ for $t$ in each term. The leading factor then becomes
$Y^\dagger\Pi_h Y$, while the Gram matrix inside the logarithm becomes
\begin{equation}
 G_h=Z^\dagger f(t-\delta H_{\rm s}+\delta(h-H))Z
     =G+\delta Y^\dagger\left[\frac{(h-H)D(t)}{\log e}+O(\delta)\right]Y .
\end{equation}
Here $f'/f=(\log f)'/(\log e)$ and the first two derivatives
of $\log f$ are bounded. We claim that, in operator norm,
\begin{equation}
 \log G_h-\log G
 =\delta\int_0^\infty (G+yI)^{-1}Y^\dagger(h-H)D(t)Y(G+yI)^{-1}dy
   +O(\delta^2).
\end{equation}
Indeed, put $S=(G+yI)^{-1/2}$ and $E=S(G_h-G)S$.
Then $E^2\le K\delta^2 R_y(G)$ since $(YS)^\dagger YS=R_y(G)\le I$.
The integrand in the resolvent formula for $\log G_h-\log G$ is
$(\log e)S[E-E^2(I+E)^{-1}]S$. The factor $\log e$ cancels in
the linear term. Since $\|(I+E)^{-1}\|_\infty\le2$ for small
$\delta$, the claim follows from
$\int_0^\infty S R_y(G)S\,dy=I$, which also bounds the leading
integral uniformly.

The same resolvent identity gives the linear approximation for
$F$. For Hermitian $L,B$ put $T_y=((\eta+y)I+iL)^{-1}$ and use
$\operatorname{Im}X=(X-X^\dagger)/(2i)$. Since
$F_\eta(L)=\tfrac12 I+(\pi\log e)^{-1}\operatorname{Im}\log(\eta I+iL)$
on the principal branch,
\begin{equation}
 F_\eta(L+B)-F_\eta(L)=\pi^{-1}\operatorname{Im}
 \int_0^\infty T_y\,iB\,T_y\,dy+O(\|B\|_\infty^2).
\end{equation}
Indeed both resolvents have norm at most $(\eta+y)^{-1}$, so the
discarded integrand is bounded by $\|B\|_\infty^2/(\eta+y)^3$.
In an eigenbasis of $L$ the linear term has entries
$F_\eta^{[1]}(l_a,l_b)B_{ab}$ by scalar integration, with the
divided difference extended continuously to the diagonal.
Translation and Gaussian averaging give the same expansion for $F$
with linear term of norm at most $\|B\|_\infty/(\pi\eta)$.

Apply this expansion at $L=u+t+\delta h+\delta\log G$ with
$B=\delta(\log G_h-\log G)$. For an orthonormal eigenbasis $Gv_a=av_a$ write $u_a=Yv_a/\sqrt a$
and $\alpha_a=u+t+\delta\log a$, counting multiplicities. Put
\begin{equation}
 k(a,b)=\int_0^\infty R_y(a)R_y(b)\,dy
       \le\sqrt{ab},
\end{equation}
where we used Cauchy--Schwarz and $k(a,a)=a$.
Up to $O(\delta^3\Tr G)$ the correction to the integrand is
\begin{equation}
 \delta^2\sum_{a,b}\langle u_a,\Pi_hu_b\rangle
 \langle u_b,(h-H)D(t)u_a\rangle
 k(a,b)F^{[1]}(\alpha_a+\delta h,\alpha_b+\delta h).
\end{equation}
The two factors $\sqrt{ab}$ from $Y^\dagger\Pi_h Y$ and the
derivative of $\log G$ give the numerator $ab$ in $R_y(a)R_y(b)$.

Set $p_j(a)=aw_j(\alpha_a)$, so $P_j u_a=p_j(a)u_a$.
Since $k$ is increasing in both arguments and homogeneous,
\begin{equation}
 \big|k(p_j(a),p_j(b))-w_j(\alpha_a)k(a,b)\big|
 \le k(a,b)|w_j(\alpha_b)-w_j(\alpha_a)|.
\end{equation}
Moreover $F^{[1]}=F'(\alpha_a)+O(\delta(1+|\log(b/a)|))$.
Thus replacing $kF^{[1]}$ by $\sum_j k(p_j(a),p_j(b))$ costs
$O(\delta^3\Tr G)$ by $\sqrt{ab}(1+|\log(b/a)|)\le K'(a+b)$
and Cauchy--Schwarz on rows and columns. Summing over $h$ gives
\begin{equation}
 \sum_h\int_0^\infty\Tr\Pi_h R_y(P_j)(h-H)D(t)R_y(P_j)\,dy
 =\mathcal K_H(P_j,D(t))
\end{equation}
by $\sum_h h\Pi_h=H$ and $\int_0^\infty R_y(P_j)^2dy=P_j$.
Finally $\int\Tr G\,dt=1$.
\end{proof}

\subsection{The one-step Gaussian comparison}\label{sec:onestep}
Under the hypotheses of Theorem~\ref{thm:main}, fix the blocklength
$N$ and a pure codeword with all one-site marginals in $\mathcal P$.
We construct a tree of rank-one measurements for the purpose of the
proof. No measurement is required of the encoder or decoder.

At a node with $k\le N$ sites left and first marginal $\pi$, choose
the POVM $M$ of Lemma~\ref{lem:slow} with $D_0=|B|^{k-1}$. Outcome
$i$ occurs with probability $p_i=\Tr M_i\pi$ and leaves a pure
conditional codeword on $k-1$ sites. We omit outcomes of probability
zero. Conditioning cannot enlarge the support of a remaining
marginal, so it still belongs to $\mathcal P$. This choice works for all smooth tests and translations below.

Let $Z$ and $Z_i$ purify the parent and child outputs, respectively.
For a faithful reference state $\tau$ write $H_\tau=-\log\tau$,
$H_{\tau,k}=-\log\tau^{\otimes k}$ and $H_{\tau,0}=0$, so $H_\sigma=H$.
For a Cauchy density $f$ as in Lemma~\ref{lem:clock}, define
\begin{equation}
 G_+(t)=Z^\dagger f(t-\delta H_{\tau,k})Z,\qquad
 \mathcal B_{Z,F}^{\tau}(u)=\int_{\mathbb R}
 \Tr G_+(t) F(u+t+\delta\log G_+(t))\,dt .
 \label{eq:potential}
\end{equation}
The nonzero eigenvalues of $G_+(t)$ are those of
$f(t-\delta H_{\tau,k})^{1/2}ZZ^\dagger f(t-\delta H_{\tau,k})^{1/2}$.
Thus the integral depends only on the receiver marginal. We suppress
the dependence on $\delta$ and $f$. Let $G_0$ be a standard normal
variable and $v$ the continuous extension in Section~\ref{sec:variance}.

\begin{boxproposition}[One-step comparison]\label{prop:onestep}
With the parameters of Lemma~\ref{lem:slow}, put
\begin{equation}\label{eq:refD}
 \tau=\tau_N=\frac{2^{\log\sigma+J_N}}{\Tr 2^{\log\sigma+J_N}},
 \qquad c_*(\pi)=\chi(\N)-\tfrac12s_N a(\pi).
\end{equation}
Then for the smooth profiles above,
\begin{equation}
 \mathcal B_{Z,F}^{\tau}(u-\delta c_*(\pi))
 \le\sum_i p_i\,\mathbb E\mathcal B_{Z_i,F}^{\tau}
       \big(u+\delta\sqrt{v(\pi)}\,G_0\big)+o(\delta^2).
 \label{eq:center-step}
\end{equation}
At fixed smoothing widths the errors are uniform over nodes,
translations and Gaussian convolutions.
\end{boxproposition}
\begin{proof}
Write $c_*=c_*(\pi)$.
Let $\xi^0$ be the joint state of the first input $A$ and the suffix
output $R$ after applying the channel only to the suffix. Its $A$
marginal is $\pi$. Then
\begin{equation}
 ZZ^\dagger=(\N\otimes\id_R)(\xi^0),\qquad
 Z_iZ_i^\dagger=p_i^{-1}\Tr_A[(M_i\otimes I_R)\xi^0].
\end{equation}

\emph{A normalization independent of the outcome.}
At each $t$ set $f_t=f(t-\delta H_{\tau,k-1})$ and
\begin{equation}
 z_t=\Tr[(\pi^{-1}\otimes f_t)\xi^0],\qquad
 \xi=(z_t)^{-1}(I\otimes\sqrt{f_t})\xi^0(I\otimes\sqrt{f_t}),\qquad
 \beta=\xi_R ,
\end{equation}
where the inverse is on the support. Then $z_t>0$,
$\int z_t\,dt=\operatorname{rank}\pi\le |A|$ and
$\xi_A\le\pi$, since $\pi^{-1/2}\xi_A\pi^{-1/2}$ is positive with
trace one. Define
\begin{equation}
 \omega=(\N\otimes\id_R)(\xi),\qquad
 A_i=p_i^{-1}\Tr_A[(M_i\otimes I_R)\xi].
\end{equation}
All these matrices have trace at most one, and $\sum_i p_i A_i=\beta$.
For $M_i=b_i|v_i\rangle\langle v_i|$ with unit $v_i$,
$A_i\le(b_i/p_i)\beta$ and $\sum_i b_i\le |A|$. Thus the hypotheses
of Lemma~\ref{lem:suffix-transfer} hold uniformly, even for nearly
singular $\pi$. We abbreviate the measures there by
$\mu_J=\mu_J[\omega,I_B\otimes\beta]$, $\mu=\mu_I$ and
$\mu_i=\mu[A_i,\beta]$, lifting local $J$ to $B\otimes R$.

\emph{The first two coefficients.}
Apply Lemma~\ref{lem:clock} at $u-\delta c_*$ with
$H_\tau=\sum_h h\Pi_h$, suffix $H_{\tau,k-1}$ and weights
$W_+,W_-$. Here $YY^\dagger=z_t\omega$ and the corresponding
child matrices are $z_t A_i$. Put $s=u+t+\delta\log z_t$.
For $\ell=\pm1$ take
$P_\ell=Y W_\ell(u-\delta c_*+t+\delta\log G)Y^\dagger$
as in Lemma~\ref{lem:clock}. Write $W=W_\ell$, $w=W(s+\delta\nu)$
and $z=\lambda-\nu$. Define
\begin{align}
 L(W)&=\sum_h\int w\,(z+h-c_*)\,d\mu_{\Pi_h}
                  -\sum_i p_i\int wz\,d\mu_i ,\\
 Q(W)&=\sum_h\int w\,(z+h-c_*)^2\,d\mu_{\Pi_h}
                  -\sum_i p_i\int w\,(z^2+v(\pi))\,d\mu_i .
\end{align}
Subtracting the sum on the right of \eqref{eq:center-step} from
its left side gives
\begin{equation}
 \sum_{\ell=\pm1}\int z_t
 \left\{\delta L(W_\ell)+\delta^2\left[
 \frac{\ell}{2c}Q(W_\ell)+\mathcal K_{H_\tau}(P_\ell/z_t,D(t))
 \right]\right\}dt+O(\delta^3).
 \label{eq:raw}
\end{equation}
Indeed, $Y\varphi(Y^\dagger Y)Y^\dagger=YY^\dagger\varphi(YY^\dagger)$
on the positive spectra. Using $YY^\dagger=z_t\omega$ in
\eqref{eq:noncomm-shift} and factoring out $z_t$ gives the parent
profile $F(s+\delta(\lambda+h-c_*))$ under $\mu_{\Pi_h}$. For child $i$ the profile is
$\mathbb E F(s+\delta(\lambda+\sqrt{v(\pi)}G_0))$ under $\mu_i$.
Expand both about $s+\delta\nu$. The constant terms cancel since
$\mu$ and $\sum_i p_i\mu_i$ have the same $\nu$ marginal.
Now use $F'=W_++W_-$, $cF''=W_+-W_-$ and homogeneity of
$\mathcal K_{H_\tau}$. The remainder is uniform by \eqref{eq:suffix-exp},
the Gaussian third absolute moment and $\int z_t\,dt\le |A|$.

\emph{The drift after reweighting.}
Take $W=W_+$ or $W_-$ and set $g(x)=\sqrt{W(s+\delta x)}$,
$G_\beta=g(\log\beta)$, $\beta_g=G_\beta^2\beta$,
$m=\Tr\beta_g>0$, and
\begin{equation}
 \widehat\xi=m^{-1}(I\otimes G_\beta)\xi(I\otimes G_\beta),\qquad
 \widehat\beta=\beta_g/m,\qquad
 T=T(\widehat\xi,\pi).
\end{equation}
The first marginal remains supported on
$\supp\pi$ and hence belongs to $\mathcal P$.
Use the subscript $g$ also for the corresponding unnormalized
reweighting of $\omega,A_i$. The bounds on $g$ in
Lemma~\ref{lem:suffix-transfer} hold for both choices. Its entropy
estimate gives
\begin{equation}
 L(W)=m\left[\chi(\N)-c_*-\mathfrak d_{\N}(\widehat\xi;M,\pi)
       +\Tr\N(\widehat\xi_A)(H_\tau-H)\right]+O(\delta^2).
 \label{eq:drift}
\end{equation}
Indeed, the parent $z$ integral becomes
$\Tr\omega_g(\log\omega_g-\log(I_B\otimes\beta_g))$
up to $O(\delta^2)$. Adding the local $H$ term gives precisely
$m D(\omega_g/m\Vert\sigma\otimes\widehat\beta)$, since the factors
of $m$ in the two logarithms cancel. The weighted child expression
is $m$ times the classical-quantum divergence in
\eqref{eq:corrected-g} with respective blocks
$p_i(A_i)_g/m$ and $p_i\widehat\beta$. The local observables commute
with the weight, so their zeroth moments transfer exactly.

On the fixed output support, Taylor expansion gives
$\log\Tr 2^{\log\sigma+J_N}=\Tr\sigma J_N+O(t_N^2)$.
Thus the last term in the brackets in \eqref{eq:drift} equals
$-\Tr J_N[\N(\widehat\xi_A)-\sigma]+O(t_N^2)$.
Using \eqref{eq:slow} and $T\ge a(\pi)$ gives
\begin{equation}
 L(W)\le -\tfrac12ms_NT
          +m(e_N+O(t_N^2))+O(\delta^2),
 \label{eq:loss}
\end{equation}
where $e_N+O(t_N^2)=o(\delta)$.

\emph{The two second-order terms.}
Put $\widehat\omega=\omega_g/m$ and let $r_i$ be the outcome
probabilities of $\widehat\xi$. With $L_j$ as in
Lemma~\ref{lem:dual-moments}, \eqref{eq:suffix-moments} gives
\begin{equation}
 Q(W)=L_2(\omega_g,2^{c_*}\tau\otimes\beta_g)
       -L_2(X,Y_p)-mv(\pi)+O(\sqrt\delta),
 \label{eq:shifted-variance}
\end{equation}
where $X=\bigoplus_i p_i(A_i)_g$ and $Y_p=\bigoplus_i p_i\beta_g$.
Indeed the parent shifts $h-c_*$ combine with the suffix logarithm
to give the spectral measure for $2^{c_*}\tau\otimes\beta_g$,
and the factors $p_i$ cancel in each child log difference.

In the first term we may replace $2^{c_*}\tau$ by $2^{\chi(\N)}\sigma$
at cost $o(1)$ by Lemma~\ref{lem:dual-moments}. Both local references
are uniformly positive and the tilted bound in the proof of
Lemma~\ref{lem:suffix-transfer} gives \eqref{eq:pair-bound}.
The same bound applies to $(X,Y_p)$. For
$Y_r=\bigoplus_i r_i\beta_g$, the pair $(X,Y_r)$ is $m$ times the
measurement pair in Lemma~\ref{lem:dual-moments}, so it too satisfies
\eqref{eq:pair-bound}.
Since $\|Y_p-Y_r\|_1=m\sum_i|p_i-r_i|\le mT$, the same continuity
estimate for both moments gives
\begin{align}
 mD(r\Vert p)&=L_1(X,Y_p)-L_1(X,Y_r)=O((mT)^{1/4}),\\
 Q(W)&=m[\mathcal V(\widehat\xi,M)-v(\pi)]+O((mT)^{1/4})+o(1).
\end{align}
Here $r=(r_i)_i$ and $p=(p_i)_i$. In the first line the
conditional states cancel, and in the second the child term
$L_2(X,Y_r)$ is precisely $m$ times the sum in \eqref{eq:dual-var}.

For the measurement term, $P_\ell/z_t=g(\log\omega-c_*)^2\omega$.
In the two spectral bases, \eqref{eq:suffix-exp} gives
\begin{equation}
 \|g(\log\omega-c_*)\sqrt\omega-(I\otimes G_\beta)\sqrt\omega\|_2^2
 =\int|g(\lambda-c_*)-g(\nu)|^2\,d\mu=O(\delta^2).
\end{equation}
Thus $\|P_\ell/z_t-m\widehat\omega\|_1=O(\delta)$ by Cauchy--Schwarz.
Since $D(t)$ is bounded and $H_\tau=H+o(1)$, linearity in the
local observable and Lemma~\ref{lem:dual-moments} give
\begin{equation}
 \mathcal K_{H_\tau}(P_\ell/z_t,D(t))
 =m\mathcal K_H(\widehat\omega,D(t))+o(1).
\end{equation}

Both second-order terms are bounded. If the braces in \eqref{eq:raw}
were at least $\epsilon_0\delta^2$ along any sequence of nodes,
profiles, signs and $t$ for some $\epsilon_0>0$, then
\eqref{eq:loss} and $s_N/\delta\to\infty$ would force
$mT\to0$. Pass to a subsequence on which $m$ converges.
If $m\to0$, both terms vanish. Otherwise $T\to0$, so
$a(\pi)$, $F_*(\widehat\xi)$, $\|\widehat\xi_A-\pi\|_1$
and $D(r\Vert p)$ all tend to zero.
Equations~\eqref{eq:corrected-g} and \eqref{eq:slow} give
\begin{equation}
 -D(r\Vert p)-2t_N-e_N\le F_\N(\widehat\xi;M)\le F_*(\widehat\xi).
\end{equation}
Thus \eqref{eq:dual-cases} holds by continuity of $a$, and both
terms vanish by Lemma~\ref{lem:dual-cancel} and continuity of $v$.
Either case contradicts \eqref{eq:loss}. Hence the braces are
at most $o(\delta^2)$ uniformly. Since $\int z_t\,dt\le|A|$,
this proves \eqref{eq:center-step}.
\end{proof}

\subsection{Iteration and binary tests}\label{sec:iteration}
Fix a pure input on $N$ sites with one-site marginals in $\mathcal P$,
and let $Z$ purify its output. We visit the sites in a uniformly
random order, using the measurement of Lemma~\ref{lem:slow} at each
step. The choice depends only on the current input marginal and the
fixed parameters, independently of the future order. For each fixed
order Proposition~\ref{prop:onestep} applies after permuting the
sites, since the channel uses are identical and the reference is a
product of identical states.

Let $\pi_t$ be the marginal at the site selected at step $t$,
conditional on the previous sites and outcomes. Write
\begin{equation}
 \bar\pi=\frac1N\sum_t\pi_t,\qquad
 \bar a=\frac1N\sum_t a(\pi_t),\qquad
 \bar v=\frac1N\sum_t v(\pi_t).
 \label{eq:path-means}
\end{equation}
Let $\tau=\tau_N$ be as in \eqref{eq:refD} and $G$ an independent
standard normal variable.

\begin{boxlemma}[Acceptance bound]\label{lem:path}
Suppose $0\le T\le I$ and
$\Tr T\tau^{\otimes N}\le 2^{-N\chi(\N)-\sqrt N\,x+o(\sqrt N)}$.
For every fixed $h>0$,
\begin{equation}\label{eq:bal-center}
 \Tr TZZ^\dagger
 \le\Pr\big\{\sqrt{\bar v}\,G\ge x-h+\tfrac12L_N\bar a\big\}+o(1).
\end{equation}
The error is uniform over inputs and tests with a common
$o(\sqrt N)$ term in the hypothesis.
\end{boxlemma}
\begin{proof}
Let $A_t=f(t-\delta H_{\tau,N})^{1/2}$. Each positive eigenvalue
$\lambda$ of $Z^\dagger A_t^2Z$ contributes mass $\lambda\,dt$
at $t+\delta\log\lambda$, with multiplicities. As $\int A_t^2\,dt=I$,
this defines a random variable $S_\delta$. Iterating
\eqref{eq:center-step} with $F=F_\eta$ gives
\begin{equation}\label{eq:path-sharp}
 \mathbb E F(S_\delta-\delta N\chi(\N)-y)
 \le \mathbb E F\big(\xi_\delta-y-\tfrac12L_N\bar a+
                       \sqrt{\bar v}\,G\big)+o(1).
\end{equation}
Indeed, the shifts $\delta c_*(\pi_t)$ sum to
$\delta N\chi(\N)-L_N\bar a/2$. Conditional on the sites and outcomes,
the Gaussian increments are independent with total variance
$\bar v$. With no sites left, \eqref{eq:potential} contributes
$\xi_\delta=t+\delta\log f(t)$ for an independent $t$ of density $f$.
The $N$ uniform errors sum to $o(1)$.

Put $r=h/5$, $s=\delta N\chi(\N)+x-2r$ and
$M_t=A_t\mathbf1_{\{|t-\delta H_{\tau,N}|\le r\}}$.
Then $\int M_t^2\,dt=\int M_t A_t\,dt=c_r I$, where
$c_r=\int_{-r}^rf(t)\,dt$. Split $A_tZ=Y_t+R_t$ by retaining
in $Y_t$ the singular values whose squares are at least
$2^{(s-t)/\delta}$. We have
\begin{align}
 \Big\|\sqrt T\int M_tY_t\,dt\Big\|_2^2
 &\le c_r\int\|Y_t\|_2^2\,dt=c_r\Pr\{S_\delta\ge s\},
 \label{eq:path-high}\\
 \Big\|\sqrt T\int M_tR_t\,dt\Big\|_2^2
 &\le O(\sqrt N)\int\Tr T M_t R_tR_t^\dagger M_t\,dt
 \label{eq:path-cs}\\
 &\le O(\sqrt N)c_r\,2^{(s+r)/\delta}\Tr T\tau^{\otimes N}=o(1).
 \label{eq:path-low}
\end{align}
For \eqref{eq:path-high}, the adjoint of $Y\mapsto\int M_tY_t\,dt$
maps $W$ to $(M_tW)_t$ and has norm $\sqrt{c_r}$.
Equation~\eqref{eq:path-cs} uses Cauchy--Schwarz on an interval
of length $O(\sqrt N)$ containing the support of $M_t$, since
$\tau_N\to\sigma>0$. The last bound uses
$R_tR_t^\dagger\le 2^{(s-t)/\delta}I$ and
$2^{-t/\delta}M_t^2\le 2^{r/\delta}\tau^{\otimes N}M_t^2$.
Thus
\begin{equation}\label{eq:cost-tail}
 c_r\Tr TZZ^\dagger\le\Pr\{S_\delta\ge s\}+o(1).
\end{equation}
Take $y=x-3r$ in \eqref{eq:path-sharp}. Its left side is at least
$F(r)\Pr\{S_\delta\ge s\}$. Outside the event in \eqref{eq:bal-center}
and on $|\xi_\delta|\le r$, the argument on the right is at most
$-r$. Since $\xi_\delta\to t$ almost surely, sending both smoothing
widths to zero after the blocklength limit gives the claim.
Indeed, $c_r F(r)\to1$, $F(-r)+\Pr\{|t|>r\}\to0$ and the measurements
are independent of both widths.
\end{proof}

\subsection{One reference for all messages}\label{sec:balance}
Set $N=n$. To relate $\bar v$ to the extrema in \eqref{eq:disp},
we need $\N(\bar\pi)$ to approach $\sigma$. We give the reference
extra weight on atypical values of empirical output observables
and then use the random order to pass to the conditional inputs.

Write $\widehat O=n^{-1}\sum_i O^{(i)}$. For a basis $(A_j)_j$
of Hermitian contractions on $B$, define
\begin{align}
 X_j&=\tfrac12\big(\widehat A_j-(\Tr A_j\tau_n)I\big),\qquad
 B_j=X_j\mathbf1_{\{|X_j|\ge n^{-1/6}\}},\label{eq:empirical}\\
 \Delta_n&=\sum_j B_j\tau_n^{\otimes n}B_j,\qquad
 \Omega_n=\frac12\left(\tau_n^{\otimes n}+
                     \frac{\Delta_n}{\Tr\Delta_n}\right).
 \label{eq:common-reference}
\end{align}
If $\Delta_n=0$, take $\Omega_n=\tau_n^{\otimes n}$. Under
$\tau_n^{\otimes n}$ each $X_j$ is distributed as the mean of
independent centered observations bounded by one. Hence
$\Tr\Delta_n\le K_0\,2^{-c n^{2/3}}$ by Hoeffding's inequality.

Fix $x\ne0$ and a test $0\le T\le I$ satisfying
\begin{equation}\label{eq:bal-cost}
 \Tr T\Omega_n\le 2^{-n\chi(\N)-\sqrt n\,x}.
\end{equation}
The test $B_jTB_j$ has cost against $\tau_n^{\otimes n}$ at most
$2(\Tr\Delta_n)\Tr T\Omega_n$. Thus Lemma~\ref{lem:path} applies
at every fixed positive threshold for large $n$. Letting that
threshold tend to infinity gives acceptance $o(1)$ uniformly on
the allowed pure inputs, since $a\ge0$ and $v$ is bounded.
By the convex hull assumption in Section~\ref{sec:support} this
holds on all inputs.

Let $U_n=U^{\otimes n}$ for the Stinespring isometry of $\N$,
omitting environment identities. By compactness
and the same convex hull assumption, a pure input $\psi$ with
marginals in $\mathcal P$ attains the maximal acceptance $\alpha$
of $T$. Then
\begin{equation}
 U_n^\dagger T U_n\psi=\alpha\psi,\qquad
 \|\sqrt T X_j U_n\|_\infty
 \le\|\sqrt T B_j U_n\|_\infty+n^{-1/6}=o(1).
\end{equation}
Fix $j$, put $O=(A_j-(\Tr A_j\tau_n)I)/2$ and $K=\N^*(O)$.
Since $X_j=\widehat O$,
\begin{align}
 \|X_jU_n-U_n\widehat K\|_\infty^2
 &=\|U_n^\dagger X_j^2 U_n-\widehat K^2\|_\infty\le 1/n,\\
 \alpha\|\widehat K\psi\|
 &=\|(\sqrt T U_n\widehat K)^\dagger\sqrt T U_n\psi\|=o(1).
\end{align}
The cross terms on different sites cancel in the first line and
$0\le\N^*(O^2)-K^2\le I$. For the converse it suffices to consider
subsequences on which $\alpha$ is bounded away from zero.

Let $\mathcal F_{t-1}$ record the sites and outcomes before step
$t$, and let $S$ be the set of $r=n-t+1$ remaining sites with
conditional input $\rho_S$. Write $K_S=r^{-1}\sum_{i\in S}K^{(i)}$.
Since the next site is uniform on $S$, for $Z_t=\Tr K\pi_t$ we have
\begin{align}
 \mu_t:=\mathbb E[Z_t\mid\mathcal F_{t-1}]&=\Tr\rho_S K_S,\\
 \mathbb E\mu_t^2&\le\mathbb E\Tr\rho_S K_S^2
   =\mathbb E_S\langle\psi|K_S^2|\psi\rangle
   \le\|\widehat K\psi\|^2+1/r .
 \label{eq:random-order}
\end{align}
For each fixed order the measurements on the visited sites
leave the original marginal on $S$ unchanged after averaging their
outcomes. For the last inequality,
counting equal and distinct pairs in a uniform $r$-subset gives
\begin{equation}
 \mathbb E_S K_S^2=\widehat K^2+
 \frac{n-r}{r(n-1)}\big(\widehat{K^2}-\widehat K^2\big)
 \le\widehat K^2+I/r\qquad(n>1).
\end{equation}
The martingale differences $Z_t-\mu_t$ are orthogonal with second
moments at most one. Consequently,
\begin{equation}
 \|\Tr O\N(\bar\pi)\|_{L^2}
 \le n^{-1/2}+\frac1n\sum_t\|\mu_t\|_{L^2}
 \le\|\widehat K\psi\|+3n^{-1/2}=o(1).
\end{equation}
Applying this to every basis element and using $\tau_n\to\sigma$
proves
\begin{equation}\label{eq:bal-predict}
 \N(\bar\pi)\longrightarrow\sigma\qquad\text{in probability}.
\end{equation}

\subsection{The limiting variance and the coding bound}\label{sec:finish}
Since $\Omega_n\ge\tau_n^{\otimes n}/2$, apply Lemma~\ref{lem:path}
with $0<h<|x|/2$. By \eqref{eq:bal-predict}, for some
$\epsilon_n\downarrow0$ we have
$\|\N(\bar\pi)-\sigma\|_1\le\epsilon_n$ except with probability $o(1)$.
Along any sequence of paths satisfying this bound, pass to a
convergent subsequence of $(\bar\pi,\bar a,\bar v)$ in the compact
convex hull of $(\pi,a(\pi),v(\pi))$ for $\pi\in\mathcal P$.

If $\bar a$ has a positive limit, the Gaussian tail in
\eqref{eq:bal-center} tends to zero since $L_n\to\infty$.
Otherwise a finite convex representation of the limit uses only
$\pi$ with $a(\pi)=0$. Lemma~\ref{lem:private-form} then gives
ensembles of peripheral outputs with means $\N(\pi)$ and average
variances $v(\pi)$. Combining them gives mean $\sigma$, so the
limiting variance lies in $[V_-,V_+]$. Dropping the nonnegative
term $L_n\bar a/2$ and letting $h\downarrow0$ yields
\begin{equation}\label{eq:bal-converse}
 \limsup_n\sup_{\rho,T:\ \Tr T\Omega_n\le 2^{-n\chi(\N)-\sqrt n\,x}}
       \Tr T\N^{\otimes n}(\rho)
 \le \max_{V_-\le b\le V_+}\Pr\{\sqrt b\,G\ge x\}.
\end{equation}
Here the tail is continuous in $(x,b)$ for $x\ne0$, including $b=0$.

\begin{proof}[Proof of the coding assertion in Theorem~\ref{thm:main}]
Choose $x\ne0$ with
\begin{equation}
 x>\sqrt{V_\varepsilon(\N)}\,\Phi^{-1}(\varepsilon)
   =\max_{V_-\le b\le V_+}\sqrt b\,\Phi^{-1}(\varepsilon).
\end{equation}
For a code with $\log M\ge n\chi(\N)+\sqrt n\,(x+\eta)$, $\eta>0$, the
fraction of decoding effects violating \eqref{eq:bal-cost} is at most
$2^{n\chi(\N)+\sqrt n\,x}/M\le 2^{-\eta\sqrt n}$, since
$\sum_m\Tr T_m\Omega_n=1$. By \eqref{eq:bal-converse} the limiting
average success is then strictly below $1-\varepsilon$, also if
$V_-=0$, in which case $x>0$. Letting $\eta\downarrow0$ and
then $x$ decrease to the stated coefficient proves the converse. Since this bound holds at every
fixed error tolerance, it also gives $C(\N)=\chi(\N)$ under the
hypotheses of Theorem~\ref{thm:main}.

The product-input bound~\cite[Eq.~(31) and Corollary~7]{tt} gives
achievability. For maximal error, apply it at
$\varepsilon'<\varepsilon$ and discard messages of error exceeding
$\varepsilon$. At least a fraction $1-\varepsilon'/\varepsilon$
remains. Assigning the discarded effects to one retained message
completes the POVM without increasing any remaining error. Let $\varepsilon'\uparrow\varepsilon$ using continuity of
the coefficient also at $1/2$.
\end{proof}

Together with Propositions~\ref{prop:exact} and~\ref{prop:equivalence}
on the full input space, this proves Theorem~\ref{thm:public}.

\section{Applications and limitations of the criterion}\label{sec:apps}
We prove Corollary~\ref{cor:classes} by verifying \eqref{eq:first}
and \eqref{eq:strongB} on $\mathcal P=\states(A)$. Throughout,
$\rho=\xi_A$, and $F$ purifies $\xi_{AR}$.

\subsection{Entanglement-breaking and Hadamard channels}
\begin{boxproposition}[A channel and its complement]\label{prop:ebhad}
If $\N$ is entanglement breaking, then $F_*(\xi)\ge d_B(\rho)$.
If its complementary channel $\N^c$ is entanglement breaking, then
$F_*(\xi)\ge d_E(\rho)$. In particular, both classes satisfy the
criterion.
\end{boxproposition}
\begin{proof}
Use the rank-one measurement with outcome $X$ in a measure-and-prepare
representation~\cite[Theorem~4]{HSR03} of $\N$ or $\N^c$, respectively.
Data processing gives $I(X:R)\ge I(B:R)$ or $I(X:F)\ge I(E:F)$.
The first and last lines of Eq.~\eqref{eq:duality} give the two
bounds, which imply \eqref{eq:first} and \eqref{eq:strongB}.
Both are sharp at any prescribed $\rho$ by taking $R$ or $F$ trivial,
respectively.
\end{proof}

\subsection{Near equality in the Schur entropy inequality}\label{sec:pc}
For the remaining classes we need a stability estimate for
the Schur entropy inequality. Let $B_0$ be positive semidefinite
with unit diagonal, $x_i,y_i\ge0$, $\sum_i(x_i+y_i)=1$, and set
\begin{equation}
 A_0=\diag(\sqrt x)B_0\diag(\sqrt x),\qquad
 J_{ij}=(A_0)_{ij}X_iX_j^\dagger,\qquad W=\bigoplus_i W_i .
\end{equation}
The rectangular matrices $X_i$ have common, possibly growing size
and $\|X_i\|_2=1$, and $W_i\ge0$ has the size of $J_{ii}$ and trace $y_i$.
By~\cite[Theorem~3.1]{wu}, applied to the positive block matrix
with blocks $\sqrt{x_i x_j}X_iX_j^\dagger$,
\begin{equation}
 \begin{aligned}
 \mathcal G(J,W)&:=S(J+W)-\sum_i S(J_{ii})-S(W)\\
 &\ge S(A_0+\diag y)-S(\diag x)-S(\diag y)=:f(x,y).
 \end{aligned}
\end{equation}
By homogeneity this also holds for arbitrary total mass.

\begin{boxproposition}[Purifying states on coherent rows]\label{prop:right}
If $\sum_k(x_k+y_k)=1$, then for each $i\ne j$,
\begin{equation}\label{eq:pc-right}
 \mathcal G(J,W)-f(x,y)\ge
 \frac{\log e}{4}|(A_0)_{ij}|^2
 \|X_i^\dagger X_i-X_j^\dagger X_j\|_1^2 .
\end{equation}
Thus if the gap tends to zero, the two states approach each other
along any path whose edge weights $|(A_0)_{ij}|$ stay bounded away
from zero.
\end{boxproposition}
\begin{proof}
Consider an affine variation of positive masses. Write
$X=\diag x$, $Y=\diag y$, $M=A_0+Y$, $T=\Tr M$ and
\begin{equation}
 U=X^{-1}\dot X,\quad D=\dot Y-UY,\quad V=MU+D,\quad R_s=(M+sI)^{-1}.
\end{equation}
Since $M$ is similar to $B_0X+Y$, we may differentiate its trace
functions along the affine pencil $M+tV$, obtained by conjugating
$B_0X(t)+Y(t)$ by the fixed $X(0)^{1/2}$. Thus
\begin{equation}
 \begin{aligned}
 \frac{\ddot f}{\log e}
 &=\Tr(MU^2+2UD+Y^{-1}D^2)
     -\int_0^\infty\operatorname{Re}\Tr(R_sV)^2\,ds\\
 &\ge\tfrac12\int_0^\infty\|R_sV-V^\dagger R_s\|_2^2\,ds\\
 &\ge\tfrac12\int_0^\infty
 \frac{\|s[M,U]-[M,D]\|_2^2}{(s+T/2)^4}\,ds
 \ge\frac{\|[M,U]\|_2^2}{4T}.
 \end{aligned}
\end{equation}
The first line uses the resolvent derivative of $\log M$ and
$M_{ii}=x_i+y_i$. Since $Y^{-1}\ge M^{-1}$, the first trace
dominates $\Tr V^\dagger M^{-1}V=\int_0^\infty\|R_sV\|_2^2ds$.
Next, $R_sV-V^\dagger R_s=R_s[M,sU-D]R_s$, and in the eigenbasis of
$M$ only off-diagonal entries contribute, with
$(s+\lambda_i)(s+\lambda_j)\le(s+T/2)^2$ for $i\ne j$.
For the last step, $s-T/4$ and $(s-T/4)^2$ integrate to $0$ and
$1/(2T)$ against $(s+T/2)^{-4}ds$ on $(0,\infty)$.

Return to $T=1$. Let $Q$ be the positive spectral projection of
$X_i^\dagger X_i-X_j^\dagger X_j$. Replacing each $X_k$ by
$\sqrt2X_kQ$ or $\sqrt2X_k(I-Q)$ gives matrices $J^\pm$ averaging
to $J$, with row masses $x_k^\pm=x_k(1\pm h_k)$,
$h_k=2\Tr QX_k^\dagger X_k-1$. Thus
$h_i-h_j=\|X_i^\dagger X_i-X_j^\dagger X_j\|_1$.

For any entrywise negative vector $\mu$, the infimum over block-diagonal
$W'\ge0$ of $\mathcal G(J,W')-\sum_k\mu_k\Tr W'_k$ is concave
in $J$~\cite[Lemma~3.2]{wu}. Applying the Schur inequality to
each branch after normalizing its nonzero rows gives
\begin{equation}\label{eq:pc-split}
 \mathcal G(J,W)\ge\inf_{y^\pm\ge0}
 \left\{\tfrac12\sum_\pm f(x^\pm,y^\pm)-\mu\cdot(\bar y-y)\right\},
 \qquad \bar y=\tfrac12(y^++y^-).
\end{equation}
Let $F_\pm(t)$ denote $f$ on the segment from $(x,y)$ to
$(x^\pm,y^\pm)$, with total mass $T_\pm(t)$. Since
$U_{kk}=\pm h_k/(1\pm th_k)$, the two entries $(i,j),(j,i)$ of $[M,U]$
give, for $0\le t<1$,
\begin{equation}
 F_\pm''(t)\ge\frac{c}{T_\pm(t)(1\pm th_i)(1\pm th_j)},\qquad
 c=\frac{\log e}{2}|(A_0)_{ij}|^2(h_i-h_j)^2 ,
\end{equation}
with $A_0$ evaluated at $0$. Convexity of the reciprocal product
on the positive orthant bounds the mean curvature below by
$c/(1+t\delta)\ge c(1-t\delta)$, where $\delta=\sum_k(\bar y_k-y_k)$.
Integrating against $1-t$ and canceling the initial $x$ derivatives gives
\begin{equation}
 \tfrac12\sum_\pm F_\pm(1)\ge f(x,y)+\mu\cdot(\bar y-y)+c/2,\qquad
 \mu=\nabla_y f-c\mathbf1/6 .
\end{equation}
For $c>0$ this slope is admissible since
$\partial_{y_k}f=\log y_k-(\log M)_{kk}\le0$ by operator monotonicity.
Equation~\eqref{eq:pc-split} now yields \eqref{eq:pc-right}.
The case $c=0$ is the Schur inequality. Zero initial masses follow
by continuity after adding small positive masses to $x_k,W_k$
and normalizing.
\end{proof}

\subsection{A coherent part with diagonal noise}\label{sec:rows}
Consider a channel of the form
\begin{equation}
 \N(\rho)=B_0\odot K\rho K^\dagger+
       \sum_j\Tr(E_j\rho)|j\rangle\langle j|,
 \qquad K=\sum_j|j\rangle\langle a_j|,
 \label{eq:rows}
\end{equation}
where $\odot$ denotes the Schur product, $B_0$ is as above,
$A_j=|a_j\rangle\langle a_j|$, $E_j\ge0$ and
$\sum_j(A_j+E_j)=I$. For $r_j=\Tr A_j\rho$, $y_j=\Tr E_j\rho$, set
$\Theta(\rho)=\diag(\sqrt r)B_0\diag(\sqrt r)+\diag y$.

\begin{boxproposition}[An input-state test]\label{prop:rows}
For a channel of the form \eqref{eq:rows}, the full-space
criterion of Theorem~\ref{thm:main} holds if
\begin{equation}
 b(\rho):=\chi(\N)-\Tr H\N(\rho)+S(\Theta(\rho))\ge0
 \qquad(\rho\in\states(A)).
 \label{eq:rowtest}
\end{equation}
This test holds in particular if on every two-dimensional subspace
$L\subseteq A$ the compressions of $\{A_j\}$ fail to span the real
space of Hermitian operators on $L$. This includes all channels
of the form \eqref{eq:rows} with at most three nonzero $a_j$.
\end{boxproposition}
\begin{proof}
Refine each $E_j$ into rank-one effects with labels $\mathcal I_j$.
Together with the nonzero $A_j$ they form a POVM $M$. Write
$p_i,\xi_i$ for the probabilities and conditional states on $R$,
omitting zero weights. For a purification matrix $Z$ of $\xi_{AR}$
with columns indexed by $F$, the output has the form $J+W$ above
with $x=r$, $X_j=(\langle a_j|\otimes I_R)Z/\sqrt{r_j}$ for
$r_j>0$ and $W_j=\sum_{i\in\mathcal I_j}p_i\xi_i$. When $r_j=0$,
$X_j$ is arbitrary with $\|X_j\|_2=1$. Hence
\begin{equation}
 \begin{aligned}
 F_*(\xi)&\ge F_\N(\xi;M)
 =\chi(\N)-\Tr H\N(\rho)+S(J+W)-\sum_i p_iS(\xi_i)\\
 &= b(\rho)+\mathcal G(J,W)-f(r,y)
 +\sum_{j:y_j>0}\sum_{i\in\mathcal I_j}p_iD(\xi_i\Vert W_j/y_j)
 \ge b(\rho).
 \end{aligned}
\end{equation}
The first line uses Eq.~\eqref{eq:duality}. Expanding the block
entropies gives the second, so \eqref{eq:rowtest} implies \eqref{eq:first}.

\emph{The input-state inequality.}
For pure $\rho$, a diagonal unitary takes $\Theta(\rho)$ to
$\N(\rho)$, so $b(\rho)=d_B(\rho)\ge0$. Join rows $i,j$ by an
edge when $i\ne j$, $r_ir_j>0$ and $(B_0)_{ij}\ne0$. With no
edges, $\Theta(\rho)=\N(\rho)$ and the same bound holds.

Otherwise, on $L=\supp\rho$ put $D_i=P_LA_iP_L/r_i$ for each
endpoint $i$. Let $\mathcal W$ be the real span of $D_i-D_j$ over
all edges. For states $\eta$ on $L$ orthogonal to $\mathcal W$,
the two weights on each edge scale by the common factor
$\Tr D_i\eta=\Tr D_j\eta$. Thus $\Theta$ is affine on this set,
$b$ is concave and $\rho$ lies in its relative interior.

Under the stated hypothesis on planes, if $\dim L\ge2$, choose
a nonzero Hermitian $Z_0$ supported on a plane in $L$ and
orthogonal to all $A_i$. The traceless direction
$Z_0-(\Tr Z_0)\rho$ belongs to $\mathcal W^\perp$ and is nonzero
since some $r_i>0$. The maximal segment through $\rho$ in this
direction has endpoints of smaller rank. Concavity and induction
prove \eqref{eq:rowtest}. Three effects cannot span the four real
dimensions on a plane.

\emph{Equality at a contact.}
Assume only \eqref{eq:rowtest}. At a contact take extensions
with $\xi_A=\rho$ and $F_*(\xi)\to0$. Then $b(\rho)=0$ and
$\mathcal G-f\to0$. For pure inputs or in the absence of edges
this gives $d_B(\rho)=0$. Otherwise $b$ attains its minimum in
the relative interior of the set above. By concavity $b$ is constant
there, so strict entropy concavity makes $\Theta$ constant as well.
Each nonzero off-diagonal entry thus forces $\Tr D_i\eta=1$
at both endpoints. Equivalently,
\begin{equation}\label{eq:spanedge}
 D_i-I_L\in\mathcal W
 \qquad\text{for every endpoint }i.
\end{equation}
Indeed $D_i$ annihilates the traceless directions in $\mathcal W^\perp$,
and evaluation at $\rho$ fixes the scalar part.

For each endpoint $i$ the conditional state on $F$ is
$\nu_i=(X_i^\dagger X_i)^{\mathsf T}=\Tr_A[(D_i\otimes I_F)\xi_{AF}]$.
Equation~\eqref{eq:pc-right} gives $\|\nu_i-\nu_j\|_1\to0$ on each
edge. By linearity, Eq.~\eqref{eq:spanedge} gives
$\|\nu_i-\xi_F\|_1\to0$ for all endpoints.

Let $S$ be the set of endpoints. By Eq.~\eqref{eq:spanedge},
$P_LA_iP_L$ for $i\in S$ span $I_L$, so their sum $P$ is
positive definite on $L$. Compress the POVM to $L$, then replace the endpoint effects
by $P^{1/2}M_j'P^{1/2}$ for a fixed rank-one informationally
complete POVM $M'$ on $L$.
This preserves the sum and the new effects span all Hermitian
operators on $L$. Complete the measurement by a basis on $L^\perp$.

In the last line of Eq.~\eqref{eq:duality} only $I(X:F)$ changes.
The old contribution $\sum_{i\in S}r_iD(\nu_i\Vert\xi_F)$
is bounded by the mutual information after merging the labels
outside $S$. This tends to zero by continuity for a fixed classical
alphabet since the merged state approaches the product of its
marginals. The new contribution is therefore also $o(1)$
since $F_*(\xi)-F_\N(\xi;M)\to0$. Pinsker's inequality and
reconstruction from the spanning effects as in Example~\ref{ex:discard}
yield $\|\xi_{AF}-\rho\otimes\xi_F\|_1\to0$. Thus $I(E:F)\to0$
by continuity for fixed $E$, and
$0\le d_E(\rho)\le F_*(\xi)+I(E:F)\to0$ by Eq.~\eqref{eq:duality}.
This proves \eqref{eq:strongB}.
\end{proof}

\subsection{Phase-covariant and qubit channels}
\begin{boxcorollary}[Phase-covariant channels]\label{prop:pc}
Every channel covariant under all diagonal unitaries as in
Corollary~\ref{cor:classes} satisfies the full-space criterion.
\end{boxcorollary}
\begin{proof}
By~\cite[Lemma~4.1]{wu}, the channel has form \eqref{eq:rows}
with $K$ nonnegative diagonal and every $E_j$ diagonal. Indeed,
normalize the positive Schur multiplier on its nonzero rows
to have unit diagonal and adjoin the identity on the other rows.
The center is diagonal by covariance and uniqueness. For
$|u\rangle=\sum_i\sqrt{\rho_{ii}}|i\rangle$ we have
$\Theta(\rho)=\N(|u\rangle\langle u|)$, with the same diagonal
as $\N(\rho)$. Hence $b(\rho)=\chi(\N)-D(\Theta(\rho)\Vert\sigma)\ge0$
by Eq.~\eqref{eq:radius}, and Proposition~\ref{prop:rows} applies.
\end{proof}

\begin{boxcorollary}[Qubit channels]\label{prop:qubit}
Every qubit-to-qubit channel satisfies the full-space criterion.
\end{boxcorollary}
\begin{proof}
Taking $d=2$ in~\cite[Lemma~5.1]{wu} gives \eqref{eq:rows} in
a suitable output basis, with two rows and $B_0$ the all-ones
matrix. Proposition~\ref{prop:rows} therefore applies.
\end{proof}
This completes the proof of Corollary~\ref{cor:classes}.

\subsection{Adding a flagged erasure}
For a strongly additive channel $\mathcal T$ and $0<\eta<1$, let
$\N_\eta(\rho)=(1-\eta)\mathcal T(\rho)\oplus\eta|e\rangle\langle e|$
on states. The independent flag multiplies the Holevo information
of every ensemble by $1-\eta$, preserving all optimal ensembles.
The center is $(1-\eta)\sigma_{\mathcal T}\oplus\eta|e\rangle\langle e|$.
Since the divergence in Eq.~\eqref{eq:auxF} vanishes on the
erasure block, Proposition~\ref{prop:strong} gives
\begin{equation}
 F_{\N_\eta,*}(\xi)=(1-\eta)F_{\mathcal T,*}(\xi)+\eta\max_M I(X:R)
 \ge\eta\max_M I(X:R).
\end{equation}
If $F_{\N_\eta,*}(\xi)\to0$, informationally complete measurement
and reconstruction give $\|\xi_{AR}-\rho\otimes\xi_R\|_1\to0$.
Hence $I(B:R)\to0$ and $d_B(\rho)\to0$ for $\N_\eta$ by
Eq.~\eqref{eq:duality}, proving \eqref{eq:stable}.
For each optimal signal the conditional log likelihood has means
$C(\mathcal T)$ and zero in the two blocks and zero variance in
the second. The law of total variance therefore gives
\begin{equation}
 V_\pm(\N_\eta)=(1-\eta)V_\pm(\mathcal T)
                 +\eta(1-\eta)C(\mathcal T)^2 .
\end{equation}

\subsection{Closure properties}\label{sec:closure}
We next consider parallel uses of different channels, a classical
choice among channels, and processing that leaves the one-use
Holevo information unchanged.

\begin{boxtheorem}[Parallel channels and a classical choice]\label{thm:closure}
Let $\mathcal T_{jh}$, $1\le j\le l$, $1\le h\le k_j$, be a fixed
finite family satisfying \eqref{eq:preserve}
on their full input spaces, with $k_j\ge1$. Put
\begin{equation}
 \mathcal T_j=\bigotimes_{h=1}^{k_j}\mathcal T_{jh},
 \qquad \mathcal T=\bigoplus_{j=1}^l\mathcal T_j .
\end{equation}
The direct sum discards coherences between input summands and
retains their orthogonal labels at the output. With
$C_{jh}=\chi(\mathcal T_{jh})$ and $V_{jh,\pm}=V_\pm(\mathcal T_{jh})$,
define
\begin{equation}
 C_j=\sum_h C_{jh},\qquad
 C=\log\sum_j 2^{C_j},\qquad p_j=2^{C_j-C}.
\end{equation}
Then $\mathcal T$ satisfies \eqref{eq:preserve},
$\chi(\mathcal T)=C$, and
\begin{equation}
 V_\pm(\mathcal T)=\sum_j p_j\sum_h V_{jh,\pm}.
\end{equation}
The unrestricted expansion of Theorem~\ref{thm:main} holds for
$\mathcal T$, including the case of a single summand.
\end{boxtheorem}
\begin{proof}
\emph{Tensor products.}
Consider two factors $\mathcal N_1,\mathcal N_2$. Their capacities
add by Proposition~\ref{prop:strong}, and their centers multiply
because product optimal ensembles are optimal. Consequently
$H_{12}=H_1\otimes I+I\otimes H_2$ for the negative logarithms of
the centers. For any
$\xi_{A_1A_2R}$ put
$\eta_{A_1B_2R}=(\id\otimes\N_2\otimes\id)(\xi)$.
First use an optimal measurement on $A_1$ for $\eta$, then on
$A_2$ for the conditional states $\xi^i_{A_2R}$. The conditional entropies of $B_2R$ cancel on adding the middle
lines of \eqref{eq:duality} for the two measurements, giving
\begin{equation}
 F_{12,*}(\xi)\ge F_{1,*}(\eta)+\sum_i r_i F_{2,*}(\xi^i)\ge0.
\end{equation}
This proves \eqref{eq:first}. Taking an infimizing sequence at a
product-channel contact shows that its first marginal is a contact.
Reversing the order gives the same for the second. For a balanced
contact, taking partial traces of the centering identity witnesses
balance of both marginals.

On the tensor product of their supports both factors thus have
form \eqref{eq:subsystem}, with $\Tr H_j\N_j(\cdot)-C_j=S(\tau_j)$ throughout.
The joint channel has this form with transmitted system $P_1P_2$
and discarded system $Q_1Q_2$. Equation~\eqref{eq:product-contact}
therefore forces the joint input to be a product across
$P_1P_2:Q_1Q_2$. Its support therefore splits too. This proves
\eqref{eq:contact} without requiring the input to be separable
across the two channel uses.

Take a capacity-achieving ensemble refined to pure inputs without
changing any output. Each member is a balanced contact. In the
notation of \eqref{eq:private-variance}, the joint centered map
is $Z_1\otimes W_2+W_1\otimes Z_2$ after ordering the factors.
In the squared norm the cross term vanishes by tracing against
$\tau_1,\tau_2$, since
$\Tr_{T_j}[(I\otimes\tau_j)W_j^\dagger Z_j]=0$. The two diagonal
terms give the sum $v_1(\rho_1)+v_2(\rho_2)$, even when the
transmitted pure state is entangled. Refining each marginal by
Lemma~\ref{lem:private-form} gives optimal ensembles for each
factor after averaging over the original ensemble, since their
means are the factor centers. Hence the average variance lies
between the sums of the corresponding extrema. Product ensembles
attain both endpoints. Induction treats any finite product.

\emph{Direct sums.}
Refining any ensemble by the output label cannot decrease its
Holevo information. With label law $q$ the optimum is
$S(q)+\sum_j q_j C_j=C-D(q\Vert p)$, so the center is
$\bigoplus_j p_j\sigma_j$. For an input $\rho$ with block weights
$q_j$ and normalized diagonal blocks $\rho_j$,
we have $\Tr H\mathcal T(\rho)-C
=\sum_j q_j(\Tr H_j\mathcal T_j(\rho_j)-C_j)$.
If $\xi^j$ is the conditional extension on block $j$, the orthogonal
outputs in \eqref{eq:selector} give
\begin{equation}
 F_*(\xi)\ge S(q)+\sum_j q_j F_{j,*}(\xi^j).
\end{equation}
This gives \eqref{eq:first} and forces a deterministic label at
contact. For a balanced contact the conditional ensemble at this
label witnesses balance in that branch, proving \eqref{eq:contact}.
Each optimal ensemble therefore uses the labels with law $p$ and
is optimal within each branch. The shift $-\log p_j$ makes the
conditional means all equal to $C$ and does not change their
variances. This proves the two stated formulas.
\end{proof}

\begin{boxcorollary}[A fixed block test]\label{cor:block}
Assume \eqref{eq:first} on the full state space. For any fixed
$k\ge1$, condition \eqref{eq:preserve} is equivalent to
\eqref{eq:contact} at the one-site marginals of all balanced
contacts of $\N^{\otimes k}$. In particular this test implies
\eqref{eq:main}.
\end{boxcorollary}
\begin{proof}
The tensor product argument above used only \eqref{eq:first} to show
that these marginals are balanced one-site contacts. Conversely,
append to any balanced contact $k-1$ pure signals from an optimal
ensemble. In any extension these pure factors are independent of the
first site and its reference. The divergence in \eqref{eq:first}
increases by $(k-1)C(\N)$, while the maximum measurement information is
unchanged, since the fixed factors can be prepared locally.
The block is thus a contact. Taking the product of a witnessing
ensemble with $k-1$ optimal pure ensembles gives balance, since the
block center is $\sigma^{\otimes k}$. The marginal sets therefore
coincide, and Proposition~\ref{prop:equivalence} applies.
\end{proof}

\begin{boxproposition}[Preprocessing and postprocessing]\label{prop:process}
Let $\mathcal T$ satisfy \eqref{eq:preserve}
on the full input space. Let $\N=\mathcal D\circ\mathcal T\circ
\mathcal R$ with $\chi(\N)=\chi(\mathcal T)$. Then $\N$ also satisfies
\eqref{eq:preserve}.
\end{boxproposition}
\begin{proof}
Let $V$ dilate $\mathcal R$ with environment $G$ and put
$\widehat{\mathcal T}=\mathcal T\otimes\Tr_G$. The trace channel is
entanglement breaking, so Proposition~\ref{prop:ebhad} and
Theorem~\ref{thm:closure} give \eqref{eq:preserve} for
$\widehat{\mathcal T}$ with capacity $C=\chi(\N)$. Thus $\N$ is an
isometric restriction of $\widehat{\mathcal T}$ followed by
$\mathcal D$. For any auxiliary channel $\M$,
\begin{equation}
 C+\chi(\M)\le\chi(\N\otimes\M)
 \le\chi(\widehat{\mathcal T}\otimes\M)=C+\chi(\M).
\end{equation}
Write $A$ for the original input, $B$ for the output before
$\mathcal D$, $Y$ for its output and $R$ for the auxiliary output.
For an ensemble with deficit $\delta=C+\chi(\M)-I(X:YR)$,
\eqref{eq:operupper} and \eqref{eq:ensemble-test} give
$I(X:BR)+I(B:R)\le C+\chi(\M)$. Hence the chain rule gives
\begin{equation}\begin{aligned}
 I(B:R\mid X)-I(Y:R\mid X)
 &=I(X:BR)-I(X:YR)+I(B:R)-I(Y:R)\\
 &\quad-I(X:B)+I(X:Y)\le\delta .
\end{aligned}\end{equation}
The ensemble before $\mathcal D$ has deficit at most $\delta$.
As $\delta\to0$, \eqref{eq:preserve} for $\widehat{\mathcal T}$
and isometric invariance give $I(A:R\mid X)-I(B:R\mid X)\to0$.
Adding the losses proves the assertion.
\end{proof}

\subsection{What strong additivity alone does not imply}\label{sec:separate}

We show that restricting the structural test to balanced contacts
can enlarge the class of channels it covers. Even this restricted
test can fail for a strongly additive channel.

\begin{boxproposition}[Two separations]\label{prop:separation}
There are strongly additive channels with a contact failing
\eqref{eq:ep-contact} but no balanced contact failing it. There
are also strongly additive channels with a balanced contact failing
\eqref{eq:ep-contact}. In particular, strong additivity does not imply \eqref{eq:preserve}.
\end{boxproposition}
\begin{proof}
Write $S_{\min}(\mathcal K)=\min_\nu S(\mathcal K(\nu))$.
Take a pair $\mathcal K,\Phi$ with
$S_{\min}(\mathcal K\otimes\Phi)<S_{\min}(\mathcal K)+S_{\min}(\Phi)$
\cite{has,fkm}. For $d$ the output dimension of $\mathcal K$,
let
\begin{equation}
 s=\inf_{\psi_{ARF}\ {\rm pure}}\big\{S(BR)-E_{\rm F}(R:F)\big\},
 \qquad 0\le s<S_{\min}(\mathcal K)\le\log d ,
 \label{eq:activated}
\end{equation}
where $B$ is the output of $\mathcal K$ and the auxiliary
dimensions are arbitrary and finite. By \eqref{eq:roof} and
Section~\ref{sec:profile}, the infimum at fixed input marginal
depends continuously on that marginal. Thus we may choose a
single marginal $\rho_*$ and a sequence of purifications of it
approaching $s$. The lower bound follows from
\eqref{eq:ic-loss} with $B,E$ in the roles of $P,Q$. For the
strict inequality take a pure minimizing input of the product
channel and apply an isometry for $\Phi$ with output $R$ and
environment $F$ to the second input. Every pure constituent of
the resulting $RF$ state lies in the isometry range and so has
entanglement at least $S_{\min}(\Phi)$. The definition of $s$ gives
$s\le S_{\min}(\mathcal K\otimes\Phi)-S_{\min}(\Phi)$.

In both examples we use \eqref{eq:selector} for channels with a
common output space. The input label is measured and then discarded.

\emph{Only unbalanced contacts fail.}
Embed $\mathcal K$ into $\mathbb C^d\oplus\mathbb C|e\rangle$.
Choose $0<u\le d/(d+1)$ with
$s=(1-u)\log[d(1-u)/u]$, possible by continuity. Include one
$\mathcal K$ branch and $2d$ one-dimensional branches preparing
the pure vectors
\begin{equation}
 \sqrt u\,|j\rangle\pm\sqrt{1-u}\,|e\rangle,\qquad 1\le j\le d .
\end{equation}
Their uniform average is
$\sigma=uI_d/d\oplus(1-u)|e\rangle\langle e|$.
Set $C=S(\sigma)=\log(d/u)-s$.
Then $\Tr H\N(\cdot)-C$ is zero on each preparation and $s$
on the $\mathcal K$ branch. By \eqref{eq:selector},
$S(BR)-E_{\rm F}(R:F)\ge\Tr H\N(\rho)-C$ for all purifications.
In particular the radius bound on pure inputs holds,
and the uniform ensemble attains $C$, verifying the claimed center,
capacity and \eqref{eq:first}. The marginal $\rho_*$ on the $\mathcal K$ branch
is a contact but has $E_{\rm P}\ge E_{\rm F}\ge S_{\min}(\mathcal K)>s$,
because every decomposition stays in that branch's isometry range.
In any centered ensemble the mean weight on the first $d$ output
coordinates must be $u$, so the $\mathcal K$ branch has zero weight.
On the preparation branches a contact must use a single label by
strict entropy concavity in \eqref{eq:selector}. All balanced
contacts therefore satisfy \eqref{eq:contact}.

\emph{A balanced contact can fail as well.}
Use output dimension $d$. Include branches
$W\mathcal K(\cdot)W^\dagger$ for all $d^2$ Weyl operators $W$,
and one-dimensional branches preparing $W\eta W^\dagger$ for
a state $\eta$ of entropy $s$. Such a state exists by continuity.
In every branch $S(BR)-E_{\rm F}(R:F)\ge s$. The uniform preparation
labels achieve $\log d-s$ with center $I_d/d$ by the Weyl twirl.
Equation~\eqref{eq:selector} proves \eqref{eq:first} for this
center since $\Tr H\N(\cdot)-(\log d-s)=s$, and gives the radius upper bound.
Embed $\rho_*$ into each $\mathcal K$ branch.
These are contacts and their uniform ensemble has mean output
$I_d/d$. Yet $E_{\rm P}\ge S_{\min}(\mathcal K)>s$ on every one.
\end{proof}

\emph{The restriction on exact optimizers.}
Under \eqref{eq:first} on the full space, a pure input
$\psi$ to $n$ uses satisfies, for each site $i$ with marginal $\rho_i$,
\begin{equation}
 nC(\N)-D(\N^{\otimes n}(\psi)\Vert\sigma^{\otimes n})
 \ge E_{\rm F}(B_i:E_i)_{U\rho_i U^\dagger}+C(\N)-\Tr H\N(\rho_i)\ge0 .
\end{equation}
For $n\ge2$ apply \eqref{eq:first} to the product channel on the
other $n-1$ sites with $B_i,E_i$ the two auxiliary systems.
The center and capacity follow from strong additivity.
For $n=1$ the first inequality is an equality. Thus none of the
contacts constructed from $\rho_*$ in the second example can be
a one-site marginal of a pure codeword with peripheral output. This estimate holds separately at each site. It leaves open
whether the losses accumulate on the scale needed for the
Gaussian converse.

\Needspace{7\baselineskip}
\section{Discussion}\label{sec:discussion}
We have established the second-order expansion of the classical
capacity for EB channels, their complements, channels covariant
under all diagonal unitaries, and all qubit-to-qubit channels.
For each of these classes, entangled codewords can improve the
logarithm of the message size by at most $o(\sqrt n)$ at any fixed
average or maximal error tolerance in $(0,1)$.

Our proof uses the behavior of nearly optimal ensembles under
data processing. Strong additivity of the Holevo information alone
does not imply \eqref{eq:preserve}, as shown in
Proposition~\ref{prop:separation}. Whether strong additivity
suffices for the second-order expansion remains open.

The example in Appendix~\ref{app:third-order} shows that even with
strictly positive dispersion, a superlogarithmic correction can
arise with product codewords alone. It would be interesting to
determine the optimal order of the remainder for this channel
and to identify conditions under which it is $O(\log n)$.

\Needspace{10\baselineskip}
\section*{Acknowledgements}
\begingroup
\tolerance=9999
\emergencystretch=3em
K.F. and Z.S. are supported in part by the National Natural Science Foundation of China (Grants No. \mbox{92470113} and \mbox{12404569}), the Shenzhen Science and Technology Program (Grants No. \mbox{QNXMB20250701091826036} and \mbox{JCYJ20240813113519025}), the Shenzhen Fundamental Research Program (Grant No. \mbox{JCYJ20241202124023031}), the General R\&D Projects of 1+1+1 CUHK-CUHK(SZ)-GDST Joint Collaboration Fund (Grant No. \mbox{GRDP2025-022}), the Guangdong Provincial Quantum Science Strategic Initiative (Grant No. \mbox{GDZX2503001}), and the University Development Fund (Grant No. \mbox{UDF01003565}). OpenAI GPT-6 Astra primarily developed the proof of the main result and assisted
in drafting and refining the manuscript. The authors independently verified all AI-assisted mathematical
content and take full responsibility for the results of the manuscript.
\par
\endgroup

\Needspace{15\baselineskip}
\appendix
\section{A superlogarithmic correction beyond second order}
\label{app:third-order}

\begin{boxproposition}[A superlogarithmic lower bound]\label{pro:superlog}
There is an EB channel $\N_*:\mathbb C^8\to\mathbb C^4$ with
\begin{equation}
 C(\N_*)=\chi(\N_*)=\frac14,\qquad V_-=V_+=V=\frac{11}{16}>0.
 \label{eq:third-parameters}
\end{equation}
For each fixed $\varepsilon\in(0,1)\setminus\{1/2\}$ there is
a constant $c_\varepsilon>0$ such that, for all sufficiently large
$n$, a product code with maximal error at most $\varepsilon$ achieves
\begin{equation}
 \log M
 \ge nC(\N_*)+\sqrt{nV}\,\Phi^{-1}(\varepsilon)
       +c_\varepsilon n^{1/3}.
 \label{eq:third-lower}
\end{equation}
\end{boxproposition}

\begin{proof}
We choose an ensemble whose Holevo information decreases to fourth
order under a perturbation, while its variance changes to first
order. We identify diagonal states with probability vectors. Let
\begin{equation}
 w=\frac18(1,1,2,4),\qquad
 b=\frac14(5,-1,-8,4),\qquad
 a=\frac{31\log e}{22}(-5,-5,-2,12).
 \label{eq:third-vectors}
\end{equation}
With coordinates indexed by $k=0,1,2,3$, direct calculation gives
\begin{align}
 \sum_k a_k=\sum_k b_k=(\log w)\cdot b&=0,\qquad
 (\log w)\cdot a=(\log e)\sum_k\frac{b_k^2}{w_k}=31\log e,\label{eq:third-linear-calibration}\\
 \sum_k\frac{b_ka_k}{w_k}&=\sum_k\frac{b_k^3}{w_k^2}=0.
 \label{eq:third-calibration}
\end{align}
For a sufficiently small fixed $\delta>0$, the qubit effects
$E_k=(w_k-\delta^2a_k)I_2+\delta b_k\sigma_x+\delta^2a_k\sigma_z$
are positive definite and sum to $I_2$, where $\sigma_x,\sigma_z$
are the Pauli matrices. Define
\begin{equation}
 \N_*(\rho)=\sum_{k=0}^3
 \Tr\!\left[\left(\bigoplus_{j=0}^3 E_{k-j}\right)\rho\right]|k\rangle\langle k|,
 \label{eq:third-channel}
\end{equation}
with indices taken modulo four. This is an EB measurement channel
on $\mathbb C^8=\bigoplus_{j=0}^3\mathbb C^2$. Its image is the
convex hull of four cyclic copies of the filled ellipse with boundary
\begin{equation}
 q_\delta(x)=w+\delta b\sin x+\delta^2a(\cos x-1),
 \qquad -\pi\le x\le\pi.
 \label{eq:third-ellipse}
\end{equation}
In each input sector the pure qubit states
$(I_2+\sin x\,\sigma_x+\cos x\,\sigma_z)/2$ trace out this boundary.
The vectors $a$ and $b$ are linearly independent by
Eq.~\eqref{eq:third-linear-calibration}.

Expanding the entropy at $w$ gives, uniformly in $x$,
\begin{align}
 S(q_\delta(x))-S(w)
 &=31(\log e)\,\delta^2\big(1-\cos x-\tfrac12\sin^2 x\big)
   +O\big(\delta^4(1-\cos x)^2\big)\label{eq:third-taylor}\\
 &=\delta^2(1-\cos x)^2\left(\frac{31\log e}{2}+O(\delta^2)\right).
 \label{eq:third-global-gap}
\end{align}
The coefficients of order $\delta^3$ vanish by
Eq.~\eqref{eq:third-calibration}. The bound on the remainder is
uniform since $\sin^2x\le2(1-\cos x)$ and all entries stay bounded
away from zero.
For sufficiently small $\delta$ the bracket is positive, so $w$
is the unique entropy minimizer on the ellipse. By strict concavity
the only minimizers in the channel image are its four cyclic
permutations. They average to $I_4/4$ and attain the radius
$2-S(w)$. Since $S(w)=7/4$ and
$\Var_{k\sim w}(\log w_k)=11/16$, the center is $I_4/4$
and Eq.~\eqref{eq:third-parameters} follows.

For the ensemble of four equally likely cyclic shifts of $q_\delta(x)$,
write $\chi(x)$ for its Holevo information and $V(x)$ for its information
variance. By analyticity, Eq.~\eqref{eq:third-global-gap} and differentiation give
\begin{align}
 \chi(x)&:=2-S(q_\delta(x))=\chi(\N_*)-\kappa x^4+O(x^5),
       \qquad \kappa>0,\label{eq:third-holevo-expansion}\\
 V(x)&:=\Var_{k\sim q_\delta(x)}(\log q_{\delta,k}(x))
       =V+2\delta x+O(x^2).
 \label{eq:third-local-expansions}
\end{align}
Here $V'(0)=\delta\sum_kb_k(\log w_k)^2=2\delta$,
by Eqs.~\eqref{eq:third-vectors} and~\eqref{eq:third-linear-calibration}.

Since $x$ will depend on $n$, we need an achievability bound
uniform near $x=0$. The four outputs commute and have uniform
average. The induced classical channel has information density
$\log(4q_{\delta,k}(x))$ for $k\sim q_\delta(x)$. Let $\imath_n$
be the sum of $n$ independent copies and set
$\log\beta=n\chi(x)+\sqrt{nV(x)}\,\Phi^{-1}(\varepsilon)-K$.
For a sufficiently large fixed $K$ and all large $n$, there is a
product code of maximal error at most $\varepsilon$ with
\begin{equation}
 \begin{aligned}
 \log M
 &\ge\log\beta+\log\big(\varepsilon-\Pr\{\imath_n\le\log\beta\}\big)\\
 &\ge n\chi(x)+\sqrt{nV(x)}\,\Phi^{-1}(\varepsilon)-\tfrac12\log n-K .
 \end{aligned}
 \label{eq:third-uniform-achievability}
\end{equation}
The first inequality is Feinstein's bound~\cite[Theorem~1]{PPV10}.
For the second, Berry--Esseen~\cite[Theorem~44]{PPV10} bounds the
probability by $\Phi(\Phi^{-1}(\varepsilon)-K/\sqrt{nV(x)})+O(n^{-1/2})$
uniformly in $x$, since the third absolute centered moment is bounded
and $V(x)$ stays bounded above and away from zero. Positivity of the
normal density at $\Phi^{-1}(\varepsilon)$ thus allows us to choose
$K$ so that the probability is at most $\varepsilon-n^{-1/2}$.

The loss $nx^4$ and the change of order $\sqrt n\,|x|$ balance
when $x=t n^{-1/6}$. Substituting Eqs.~\eqref{eq:third-holevo-expansion}
and~\eqref{eq:third-local-expansions} in
Eq.~\eqref{eq:third-uniform-achievability} gives
\begin{equation}
 \begin{split}
 \log M
 &\ge nC(\N_*)+\sqrt{nV}\,\Phi^{-1}(\varepsilon)\\
 &\quad+\left(\frac{\delta}{\sqrt V}\,\Phi^{-1}(\varepsilon)t
            -\kappa t^4\right)n^{1/3}
       -O_{t,\varepsilon}(n^{1/6}+\log n).
 \end{split}
 \label{eq:third-balance}
\end{equation}
For $\varepsilon\ne1/2$, choose $t$ with the sign of $\Phi^{-1}(\varepsilon)$.
For sufficiently small $|t|>0$, the coefficient of $n^{1/3}$ is positive,
proving Eq.~\eqref{eq:third-lower}.
The bound therefore holds under either error criterion.
\end{proof}

\Needspace{6\baselineskip}
\phantomsection
\end{document}